\documentclass[fleqn,usenatbib,useAMS]{mnras}

\usepackage[switch,mathlines]{lineno}
\usepackage{graphicx}
\usepackage{amsmath}
\usepackage{mathtools}
\usepackage{booktabs}
\usepackage{longtable}
\usepackage{multirow}
\usepackage[normalem]{ulem}
\usepackage{xcolor}
\usepackage{comment}
\usepackage{changepage}
\usepackage{tabularray}
\usepackage{orcidlink}
\graphicspath{{./}{Figure/}}

\newcommand{\NC}{\textsc{NewCluster}}

\newcommand{\SKIRT}{\textsc{SKIRT}}

\newcommand\edel{\bgroup\markoverwith{\textcolor{red}{\rule[0.5ex]{2pt}{0.8pt}}}\ULon}

\usepackage[T1]{fontenc}
\usepackage{ae,aecompl}
\usepackage{newtxtext,newtxmath}

\title[NewCluster: Live Dust Modelling and Obscuration]{Spatially Resolved Dust Obscuration at $z=5$: Insights from Live Dust Modelling}

\author[Changyeon Yu et al.]
{Changyeon Yu$^{1}$\orcidlink{0009-0007-9124-894X},
J. K. Jang$^{1}$\thanks{E-mail: \href{mailto:starbrown816@gmail.com}{starbrown816@gmail.com} (JKJ)
\href{mailto:yi@yonsei.ac.kr}{yi@yonsei.ac.kr} (SKY)
}\orcidlink{0000-0002-0858-5264},
Yohan Dubois$^{2}$\orcidlink{0000-0003-0225-6387},
Maarten Baes$^{3}$\orcidlink{0000-0002-3930-2757},
Gyeong-Hwan Byun$^{1}$\orcidlink{0009-0007-8611-3813},
\newauthor
Francisco Rodr\'{\i}guez Montero$^{4}$\orcidlink{0000-0001-6535-1766},
Sukyoung K. Yi$^{1}$\orcidlink{0000-0002-4556-2619}
\\
$^{1}$Department of Astronomy, Yonsei University, Seoul 03722, Republic of Korea
\\
$^{2}$Institut d’Astrophysique de Paris, Sorbonne Université, CNRS, UMR 7095, 98 bis bd Arago, 75014 Paris, France
\\
$^{3}$Sterrenkundig Observatorium, Universiteit Gent, Krijgslaan 281, B-9000 Gent, Belgium
\\
$^{4}$Kavli Institute for Cosmological Physics, University of Chicago, Chicago, IL 60637, USA
}
\date{Accepted 2026 December 1. Received 2026 November 30; in original form 2026 September 26}

\pubyear{\the\year{}}

\begin{document}
\label{firstpage}
\pagerange{\pageref{firstpage}--\pageref{lastpage}}
\maketitle

\begin{abstract}
Dust absorbs stellar UV/optical emission and re-emits the energy at infrared wavelengths, shaping the spectral energy distributions and observed morphologies of galaxies. 
Yet its spatial distribution relative to stellar emission remains poorly constrained, particularly at high redshift. 
We employ the \NC\ spin-off simulation, which incorporates a live dust model, and use the Monte Carlo radiative transfer code \mbox{\sc \small SKIRT} to generate mock observations of $z=5$ star-forming main-sequence galaxies representative of the ALMA-CRISTAL population.
The live dust model reproduces key far-infrared (FIR) properties of high $z$ galaxies and predicts dust-continuum emission more extended than the UV emission, consistent with CRISTAL measurements. 
By contrast, assigning dust using a fixed dust-to-metal (DTM) mass ratio produces substantially different UV and dust morphologies and systematically higher integrated obscured fractions.
Our results suggest that attenuation depends not only on total dust content but also on star-to-dust geometry. 
On resolved scales, we find little evidence for a positive correlation between obscured fraction and stellar-mass surface density, consistent with the characteristic behaviour of CRISTAL galaxies. 
Finally, our model predicts a dust temperature of $47\,{\rm K}$ for our sample from modified blackbody fitting, consistent with ALPINE galaxies.
Dust temperature increases with specific star formation rate and reaches $\sim75\,{\rm K}$ in galaxy centres; assuming a fixed FIR SED can change the inferred IR luminosity by up to a factor of six.
These results demonstrate the importance of live dust modelling for reliably investigating the dust morphology and obscuration of high $z$ galaxies.
\end{abstract}

%%%%%%%%%%%%%%%%%%%%%%%%%%%%%%%%%%%%%%%%%%%%%%%%%%
%%%%%%%%%%%%%%%%%%%%%%%%%%%%%%%%%%%%%%%%%%%%%%%%%%
%%%%%%%%%%%%%%	[Introduction]  %%%%%%%%%%%%%%%%%%
%%%%%%%%%%%%%%%%%%%%%%%%%%%%%%%%%%%%%%%%%%%%%%%%%%
%%%%%%%%%%%%%%%%%%%%%%%%%%%%%%%%%%%%%%%%%%%%%%%%%%

\section{Introduction}
\label{sec:introduction}

% P1. The importance of FIR emission in dust investigation
Far-infrared(FIR) emission provides a direct probe of dust in galaxies as dust grains absorb ultraviolet (UV) and optical emissions from stars and nebulae, and re-emit the absorbed energy as thermal emission at infrared-to-submillimetre wavelengths.
Dust emission can be used to trace the dust mass \citep{Hildebrand83} and the dust-obscured star formation that is missed by UV emission \citep{Kennicutt98}.

% P2. ALMA changed our view of dust at high-z
With the advent of Atacama Large Millimeter/submillimeter Array (ALMA) observations, FIR observations have shed new light on the study of dust properties of high-redshift galaxies by enabling sensitive measurements of FIR-continuum emission.
These observations have revealed significant dust-obscured star formation even in the early Universe, drawing increasing attention to the role of dust in shaping our view of high-redshift galaxies.
With growing samples, ALMA surveys, including ALPINE, REBELS, CRISTAL, and ALCS, have shown that dust-obscured star formation depends on galaxy stellar mass and redshift \citep{Fudamoto20, Algera23, Inami22, Mitsuhashi24, Bouwens20,Ciesla25,Smit&Bowler26,Fujimoto24}.
These findings indicate that the obscured component evolves along with the build-up of galaxies.
Given that the early Universe represents an important stage of dust build-up, investigating the obscured component is therefore key to understanding the dust evolution at high redshift.

% P3. From integrated properties to spatially resolved properties
Studies of dust emission in high-redshift galaxies have primarily focused on the integrated dust properties of galaxies.
However, integrated studies alone put limits on our understanding of the spatial extent of dust within galaxies.
The spatial distribution of dust can significantly alter the optical depth along different lines of sight, leading to variations in dust attenuation.
Such variations, in turn, affect the integrated dust-obscured star formation.
Spatially resolved observations are essential for determining how dust is distributed within galaxies and where obscured star formation occurs.

% p4. Unexpected dust morphology
Recent spatially resolved observations have begun to reveal the unexpected internal structures of dust and stars in high-redshift galaxies.
The [\ion{C}{ii}] Resolved ISM in STar-forming galaxies with ALMA (CRISTAL) survey targets the main-sequence star-forming galaxies at $4<z<6$ and provides useful insight into the spatial distribution of dust, gas and stellar components through spatially resolved multi-wavelength observations \citep{Herrera-Camus25}. 
Interestingly, the dust-continuum emission for CRISTAL galaxies is, on average, more extended than the UV emission by a factor of $\sim2$ \citep{Mitsuhashi24}.
The extended dust emission contrasts with the compact FIR emission commonly found in more IR-luminous galaxies, such as dusty star-forming galaxies (DSFGs) and submillimetre galaxies (SMGs).
Beyond the difference in morphology, \citet{Li24} showed that the spatially resolved relation between the obscured fraction of star formation and stellar mass surface density differs from the corresponding integrated relation.
On kiloparsec scales, they found no clear correlation between the two quantities, with central regions with higher stellar mass surface density exhibiting lower values.

% 5. Simulation - observation tension
To understand the spatial distribution of dust revealed by dust-continuum emission of star-forming main-sequence galaxies, it is important to identify the physical origin of the extended dust distribution.
\citet{Pozzi24} compared the dust effective radii of ALPINE galaxies with predictions from cosmological simulations \citep{Cochrane19, Popping22}.
They found that the simulated galaxies generally predict more compact dust emission, although a few samples with comparable stellar mass exhibit extended spatial distribution.
Likewise, \citet{Mitsuhashi24} compared the effective radii of UV and dust-continuum emission for CRISTAL galaxies and found that dust emission is more extended than UV emission in these main-sequence star-forming galaxies.
This behaviour contrasts with the predictions of \citet{Popping22}, who showed that dust-continuum emission of simulated galaxies is generally more compact than UV emission.

% 6. Previous dust modelling in numerical simulations
The discrepancy between observations and simulations raises the question of how the modelling of the spatial distribution of dust affects observable properties.
A rigorous comparison between these observations and theoretical predictions can provide clearer insight into the total amount and spatial distribution of dust-obscured star formation, as well as the associated observational uncertainties.
Many theoretical studies have attempted to model dust grains in galaxy simulations.
However, rather than tracking the dust life cycle self-consistently (``live'' dust model), these studies often assume that dust mass scales with metallicity, adopting either a fixed dust-to-metal mass ratio (DTM) or an empirical scaling relation.
In such approaches, dust mass is prescribed from metal mass rather than calculated during the simulation (e.g., \citealp{Camps16,Camps18,Baes20,Baes24,Baes26, Cochrane19,Popping22}).
Consequently, these approaches may not fully capture the spatial distribution of dust arising from its evolution.

% p7. Live dust modelling.
Recent developments in dust modelling have enabled cosmological simulations to implement live dust models and evolve dust mass self-consistently (e.g., \citealp{McKinnon17, Li19, Graziani20, Granato21, Trebitsch21,Choban22, Lewis23,DiCesare23, Choban24, Byun25, Ocvirk2025, Trayford26, Dangelo26}).
These models account for key processes in the dust life cycle, including dust production, destruction, and grain-size evolution.
The timescale governing the evolution of dust composition and grain-size distribution can be longer than the characteristic timescales over which the local physical conditions change, particularly in the dense and turbulent interstellar medium (ISM).
As a result, dust properties retain a significant memory of Lagrangian evolution, which is difficult to capture using simple dust-allocation prescriptions.
Live dust models therefore realistically estimate the spatial distribution of dust.

% p8. Dust temperature.
The benefits of tracking the dust life cycle extend beyond the dust morphology.
Dust temperature is also sensitive to local physical conditions, such as the radiation field and dust grain properties.
By accounting for spatial variations in dust abundance and grain properties, the live dust model allows us to investigate how these variations affect dust temperature and the resulting FIR emission.

% p9. Our work
Our work builds on previous theoretical studies by directly comparing the simulated predictions with resolved observations from the ALMA-CRISTAL survey.
In this paper, we use a cosmological zoom-in simulation that employs a live dust model to study the dust properties of galaxies at $z=5$.
We post-process the simulation outputs with a radiative transfer model to generate mock observations.
By comparing the predicted observables with observations, we characterise both the global and spatially resolved properties of dust.
We examine the relative spatial distributions of UV and dust emission within galaxies and the relation between the obscured fraction of star formation and other local galaxy properties.
Finally, we assess the systematic biases in the inferred quantities arising from the adopted FIR SED shape and characterise the dust temperature distribution of our simulated galaxies.

%%%%%%%%%%%%%%%%%%%%%%%%%%%%%%%%%%%%%%%%%%%%%%%%%%
%%%%%%%%%%%%%%%%%%%%%%%%%%%%%%%%%%%%%%%%%%%%%%%%%%
%%%%%%%%%%%%%%	[Methodology]  %%%%%%%%%%%%%%%%%%%
%%%%%%%%%%%%%%%%%%%%%%%%%%%%%%%%%%%%%%%%%%%%%%%%%%
%%%%%%%%%%%%%%%%%%%%%%%%%%%%%%%%%%%%%%%%%%%%%%%%%%

\section{Methodology}

\subsection{Simulation}
\label{sec:sub-simulation}

We use the \NC\ spin-off simulation (hereafter NCso) in our analysis \citep{Jang26}. 
The adopted subgrid physics and numerical implementation are identical to those of the \NC\ simulation \citep{Han26}. 
NCso is designed to test the dust modelling of \citet{Dubois24} in a high-redshift zoom-in cosmological setting, with the final snapshot at $z=5$. 
For a more detailed explanation of our implementation, we direct readers to \citet{Jang26}. 
Here, we briefly introduce the physical prescriptions relevant to this work.

%%%%%%%%%%%%%%%%%%%%%%%%%%%%%%%%%%%%%%%%%%%%%%%%%%
%%%%%  [Figure] - [example galaxy mock images]
\begin{figure*}
\centering
\includegraphics[width=0.95\textwidth]{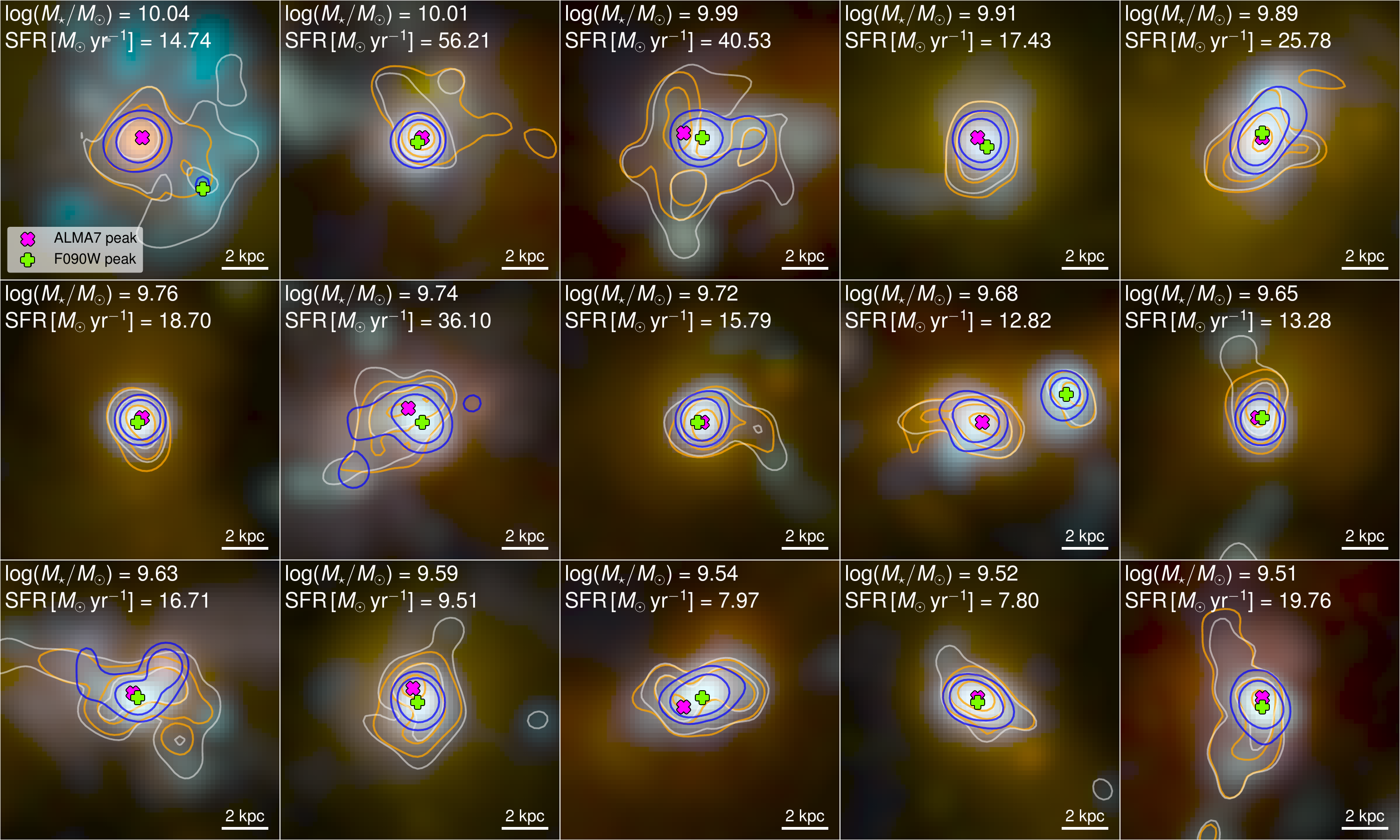}
\caption{
Spatial distributions of dust, cold gas, and recent star formation for the 15 most massive galaxies in the NCso simulation.
The background images show mock JWST composite-colour images constructed from the JWST/NIRCam F444W, F277W, and F150W bands, assigned to red, green, and blue, respectively.
The images are PSF-matched to the F444W resolution at $z=5$.
The overlaid contours show the intrinsic projected distribution of dust (yellow), cold gas (white), and recent star formation (blue), as directly obtained from the simulation.
The physical properties of each galaxy are listed in the upper-left corner of each panel.
The peaks of the dust emission (ALMA Band 7; magenta crosses) and UV emission (JWST/NIRCam F090W; lime plus signs) are also marked.
This figure highlights the complex spatial distributions of stars, gas, and dust in high-redshift galaxies.
}
\label{fig:Figure1}
\end{figure*}
%%%%%%%%%%%%%%%%%%%%%%%%%%%%%%%%%%%%%%%%%%%%%%%%%%

NCso is performed using RAMSES-yOMP \citep{Han25}, a specific branch of the RAMSES code \citep{Teyssier02} that improves computational speed and load balancing through the use of Message Passing Interface and Open Multi-Processing. 
The initial conditions for the zoom-in regions are produced using MUSIC \citep{Hahn&Abel11}. 
We first run a dark-matter (DM) only simulation in a cosmological box of volume $(100\,h^{-1}\,{\rm Mpc})^3$, with a refinement level of 12.
We then select a galaxy cluster with a halo mass of $4.7 \times 10^{14}\,M_{\odot}$ as the target for the zoom-in simulation.
All DM particles within $3.5R_{\rm vir}$ of the target halo are identified.
The resulting zoom-in region is defined by the convex hull enclosing all identified particles.
The final zoom-in volume is $(28.5\,{\rm cMpc})^3$.
The dark matter mass resolution is $1.3 \times 10^6 \, M_{\odot}$, and the minimum stellar particle mass is $\sim 2.5 \times 10^4\,{M_{\odot}}$. 
The finest refinement level in our simulations corresponds to a spatial resolution of $68\,{\rm pc}$ at $z=0$.
For the cosmological parameters, we adopt the WMAP7 cosmology, with $\Omega_{\rm b} = 0.0455$,$\Omega_{\rm m} = 0.272$, $\Omega_{\Lambda}=0.728$,$h_0 = 0.703$, $n_{\rm s}=0.967$, and $\sigma_8=0.810$.

Star formation is based on the gravo-thermo-turbulent model of \citet{Kimm17}, but without the turbulent Jeans length criterion, following \citet{Dubois21}.
At each time step, stars form within cells with gas densities above $5\,{\rm H\,{cm}^{-3}}$.
Each stellar particle is treated as a simple stellar population following the \citet{Chabrier03} initial mass function and is modelled using Starburst99 \citep{Leitherer99, Leitherer14}.
We adopt a metallicity floor of $10^{-3} Z_{\odot}$ for both gas cells and newly formed stellar particles.
Stellar feedback is implemented through stellar winds, as well as Type II and Type Ia supernovae, following the mechanical feedback scheme of \citet{Kimm&Cen14}. 
The implemented heating and cooling processes are based on the model proposed by \citet{Dubois21}.
We utilise a UV background from \citet{Haardt&Madau96} at redshift $z=10$. Regarding chemical information, we track a total of 10 species (H, D, He, C, N, O, Mg, Fe, Si and S).

We track the life-cycle of dust grains by consistently calculating their production, destruction, and changes in grain size.
We consider two types of dust grains: carbonaceous and silicate grains. 
Carbonaceous grains are modelled as amorphous carbon grains, while silicate grains are considered amorphous structures with a fixed olivine composition of $\rm{MgFeSiO_4}$. 
For each composition, the grains are categorised into two size bins as described by \citet{Hirashita15}: a small grain bin centred at $a_{\rm S} = 5\,{\rm nm}$ and a large bin centred at $a_{\rm L} = 0.1\,{\rm \mu m}$. 
Within each bin, we assume a log-normal grain-size distribution with a width of $0.75$.

Dust mass growth is considered through two primary mechanisms.
One process is stellar dust production originating from the stellar ejecta. 
The dust yield is determined by the metal mass available in the stellar ejecta and the condensation efficiencies, which specify the fraction of gas-phase metals converted into dust \citep{Dwek98}.
We adopt the prescription of \citet{Dubois24} for dust yields from stellar ejecta.
The condensation efficiencies depend on the type of stellar ejecta, including those from AGB stars, Type II and Type Ia supernovae.
For AGB stars, the condensation efficiencies further depend on the carbon-to-oxygen abundance ratio (C/O) in the stellar ejecta.

Another process is gas accretion onto dust grains, where gas-phase metals adhere to existing grains, leading to an increase in the total dust mass.
The timescale for gas accretion of chemical species $i$ and size bin $j$ is given by \citet{Dubois24} as 
\begin{equation}
\begin{split}
t_{{\rm acc},i,j} =\;& 0.28\,\alpha^{-1}\,a_{0.005,j}\,s_{3,i} \\
&\times \frac{A_X^{1/2} f_X}{E_i(a_j) Z_X}
\left( \frac{n}{1\,{\rm H\, cm^{-3}}} \right)^{-1} \left( \frac{T}{50\,{\rm K}} \right)^{-\frac{1}{2}}\, {\rm Myr},
\end{split}
\end{equation}
where $\alpha$ is the sticking coefficient of a dust grain, which depends on the gas temperature.
$a_{0.005,j} = a_j/5\,\rm nm$ is grain size, and $s_{3,i} = s_i/3\,\rm g\,cm^{-3}$ is grain material density. 
$X$ denotes the least abundant element relative to the amount required to form each dust species $i$ (C for carbonaceous grains and Mg, Fe, Si, O for silicate grains).
$A_X$ is the atomic weight, and $f_X$ is its mass fraction in the grain composition.
$Z_X$ is the total(gas+dust) mass fraction.
The gas density and gas temperature are represented by $n$ and $T$, respectively.
We account for the unresolved gas structure shaped by local turbulence by integrating the accretion rate over a log-normal PDF.

One of the key factors determining the gas accretion timescale is the Coulomb enhancement factor $E_i(a_j)$, which accounts for electrostatic effects between charged grains and ionised gas.
\citet{Weingartner&Draine99} calculated this factor as a function of grain size and chemical composition for three typical ISM phases, taking into account the grain charge distribution under the corresponding physical conditions.
Following \citet{Dubois24}, we make use of representative values from these calculations in our treatment of the Coulomb enhancement factor.
We simply adopt $E=1$, except under conditions characteristic of the cold neutral medium (gas temperature $T<2\times10^4\,{\rm K}$ and number density $n_{\rm H} >10\,{\rm H}\,{\rm cm}^{-3}$), for which we adopt $E_{\rm Sil} (5\,{\rm nm}) =10$ and $E_{\rm C} (0.1\,{\rm \mu m}) = 0$.
A more detailed treatment of dust grain charging may further refine the estimates of the Coulomb enhancement factor and the grain growth efficiency \citep{Glatzle22, Curro26}.
We leave an investigation of these effects to future work.

In this model, dust can be destroyed through two different physical processes. 
Dust grains in the ISM are destroyed by non-thermal sputtering in supernova-driven shocks. The destruction efficiency follows the size-dependent formula of \citet{Aoyama20}. 
The other process is thermal sputtering, in which energetic gas particles in hot gas collide with dust grains and transfer sufficient kinetic energy to eject atoms from the grain surface. 
The sputtering efficiency follows the fitting formula of \citet{Hu19}. In addition, we consider the grain-size evolution. 
This translation between grain-size bins does not change the total amount of dust. 
Coagulation transfers dust mass from the small-grain bin to the large-grain bin, whereas shattering transfers dust mass from the large-grain bin to the small-grain bin.
We follow the prescriptions for coagulation and shattering described by \citet{Dubois24}.

\subsection{Mock imaging}
\label{sec:sub-mockimaging}

To generate broadband mock images and spectral energy distribution (SED) cubes for simulated galaxies in NCso, we use the three-dimensional Monte Carlo radiative transfer code \SKIRT\ 9 \citep{Camps&Baes20}. 
The radiation emitted by each stellar particle is modelled using a set of SED templates, and the resulting photon packets are propagated through the ISM.
\SKIRT\ models the interaction between radiation and dust grains, including the absorption and scattering of radiation, and thermal dust emission.
The dust distribution predicted by our live dust model is directly imported from the cells into \SKIRT\ using the \texttt{CellSnapshot} class.
Finally, the reprocessed radiation emerging from the simulation is recorded with \texttt{FullInstrument}, which serves as a synthetic instrument for generating mock SEDs.
It provides not only the integrated SEDs but also the spatially resolved SEDs for individual regions within the galaxy.
In the following, we describe the \SKIRT\ configuration adopted for our mock observations.

For stellar emission, we assign one of the two SED templates to each stellar particle depending on its age $t$. 
For the old stellar population ($t > 30\, {\rm Myr}$), we adopt the BPASS (Binary Population And Spectral Synthesis) v.2.2.1 stellar population model \citep{BPASS}, assuming a Chabrier IMF \citep{Chabrier03} with an upper mass limit of $300\, M_{\odot}$. 
The SED template is parametrised by stellar mass, metallicity, and age.

For the star-forming regions ($t \leq 30\,{\rm Myr}$), we employ the TODDLERS template library \citep{TODDLERS23, TODDLERS24} with the \textit{SFRNormalized} mode \citep{Kapoor26}, which includes a birth cloud surrounding the young stellar population.
The library is parametrised by four quantities: stellar metallicity ($Z_{\star}$), birth-cloud density, star formation rate (SFR) and star formation efficiency (${\rm SFE} = M_{\star,0}/M_{\rm gas}$), where $M_{\star,0}$ is the stellar particle mass at birth and $M_{\rm gas}$ is the gas mass of its host cell.
We use the metallicity of each individual star particle in the simulation as an input parameter.
For the birth-cloud density, we use the gas density of each cell at the time of star formation as the input parameter, which is recorded in the simulation output for each cell.
The SFR used for the TODDLERS template is estimated as $M_{\star,0}/t$.
Finally, the star formation efficiency is fixed at $0.045$, corresponding to the median value estimated from individual young stellar particles.
To avoid double extinction by birth clouds, dust associated with star-forming regions is removed (\textit{includeDust=``false''}).
This setting retains only the dust-free incident stellar continuum, excluding attenuation and thermal emission by birth-cloud dust.

In our radiative transfer post-processing, we adopt $5\times10^8$ photon packets per galaxy as our fiducial setting.
We account for the stochastic heating of small dust grains by calculating non-equilibrium dust temperature distributions.
We also include dust self-absorption and iteratively recalculate the secondary dust emission.
Each stellar particle is represented as a smoothed particle source with a physical smoothing length of $70\,{\rm pc}$, which is comparable to the spatial resolution of the finest refinement level of NCso.
The dust abundances are determined from the four distinct bins predicted by our live dust model, which differ in grain size and composition.
For each grain population, we adopt a log-normal grain size distribution, with characteristic grain sizes of $a=5\,{\rm nm}$ and $a=0.1\,{\rm \mu m}$ for the small and large grain populations, respectively, and a width of $0.75$.
The grain-size distribution spans $1\,{\rm nm}\mbox{--}1\,\mu{\rm m}$ and is discretised into 15 size bins uniformly distributed in log space for each grain population.
The corresponding dust optical properties are adopted from \citet{Weingartner&Draine01}.
At $z>4$, cosmic microwave background (CMB) radiation can contribute to dust heating by acting as a thermal bath for dust grains \citep{daCunha13}. 
We include CMB heating in the calculation of our mock spectra.

In addition to our post-processing simulation, we also examine a fixed DTM assumption (hereafter F-DTM) to study its effect on the global dust distribution within galaxies.
For the F-DTM model, we adopt the dust-to-metal mass ratio of 0.16, following \citet{Ismail26}. 
This value is estimated from a redshift-dependent scaling relation calibrated against the UV luminosity function \citep{Vogelsberger20}.

\subsection{SED fitting}
\label{sec:sub-SED}

To infer the physical properties within each pixel, we employ the SED fitting code BAGPIPES~\citep{BAGPIPES}. 
In this section, we summarise the SED modelling parameters adopted in our analysis. 
Using spatially resolved photometric data from the ALMA-CRISTAL survey, previous studies have examined how the inferred physical properties depend on the model assumptions and parameter choices \citep{Accard25, Li24, Lines25, Tsujita26}.  
We refer readers to these studies for a detailed discussion of the model dependence.

We assume a delayed-$\tau$ star formation history, with the allowed age ranging from $10\,\rm{Myr}$ to $1.2\,\rm{Gyr}$ and the timescale $\tau$ from $100\,{\rm Myr}$ to $3\,{\rm Gyr}$.
The stellar metallicity is fixed at $0.5\,{\rm Z_{\odot}}$, assuming solar metallicity ${\rm Z_{\odot}}=0.02$.
We include nebular emission, allowing the ionisation parameter to vary over $-4 < \log_{10}(U) < -1$.

We allow the V-band attenuation $A_{\rm{v}}$ to vary from 0 to 2\,mag.
Dust attenuation is modelled using the two-component dust attenuation law of \citet{Charlot&Fall00}, which distinguishes between attenuation associated with the diffuse ISM ($A_{\rm{v,ISM}}$) and birth clouds($A_{\rm v,BC}$).
We assume a birth-cloud lifetime $t_{\rm BC}$ of $10\,{\rm Myr}$.
For old stellar populations ($t>t_{\rm BC}$), the stellar light is attenuated only by the diffuse ISM, while young stellar populations ($t\leq t_{\rm BC}$) experience attenuation from both the diffuse ISM and birth clouds.
We fix the additional birth-cloud attenuation factor to $\eta = 2$, 
where $\eta$ sets the total V-band attenuation of young stellar populations relative to the diffuse ISM.
The V-band attenuation from the birth clouds and diffuse ISM are related by $A_{\rm v,BC} = (\eta -1) A_{\rm v, ISM}$.
For both components, we adopt the same power-law wavelength dependence with an exponent of $-0.7$.

We perform the SED fitting using seven filters: the Hubble Space Telescope (HST) F814W and F160W filters, and the JWST F090W, F115W, F150W, F277W and F444W filters.
\citet{Li24} investigated the impact of including ALMA Band 7 observations in the SED fitting and highlighted the importance of FIR constraints.
Nevertheless, we exclude the ALMA Band 7 dust continuum from our fiducial SED fitting.
This choice is motivated by the fact that FIR constraints force the fitting to be sensitive to the energy-balance assumption, which could break down on resolved scales when UV and FIR emission are spatially decoupled in high-redshift galaxies.
Our main result remains unchanged whether or not ALMA Band 7 is included in the SED fitting.

\subsection{Total infrared luminosity}
\label{sec:sub-infrared lumionsity}

One of the intriguing quantities derived from the FIR spectra is the total infrared luminosity $L_{\rm IR}$, which is obtained by integrating the luminosity over the rest-frame wavelength range $8\, {\rm \mu m} \leq\ \lambda_{\rm rest} \leq1000\, {\rm \mu m}$.
Thermal emission from dust grains dominates the SED over this wavelength regime, thus making $L_{\rm IR}$ a useful tracer of dust-obscured star formation in galaxies.
However, most of the CRISTAL galaxies have only single-band coverage in the FIR, making it difficult to constrain $L_{\rm IR}$ (or dust temperature $T_{\rm{dust}}$ and dust emissivity index $\beta$) directly from their FIR SEDs.
An alternative approach addressing this limitation is to adopt an assumed FIR SED shape to estimate $L_{\rm IR}$ from single-band observations \citep{Li19,Mitsuhashi24,Accard25}, in which $L_{\rm IR}$ is derived based on the best-fitting dust emission SED model of \citet{Bethermin20}.
To ensure a fair comparison with observations, we infer $L_{\rm IR}$ for the NCso galaxies from the mock ALMA Band 7 continuum flux using a fixed FIR SED shape, assuming $\nu L_{158 \mu \rm{m}} / L_{\rm IR} = 0.133$, rather than directly integrating the well-sampled FIR SED generated by SKIRT. 

\section{Results and Discussion}

\subsection{Global galaxy properties}
\label{sec:sub-global galaxy properties}

%%%%%%%%%%%%%%%%%%%%%%%%%%%%%%%%%%%%%%%%%%%%%%%%%%
%%%%%  [Figure] - [Global physical properties]
\begin{figure*}
\centering
\includegraphics[width=0.95\textwidth]{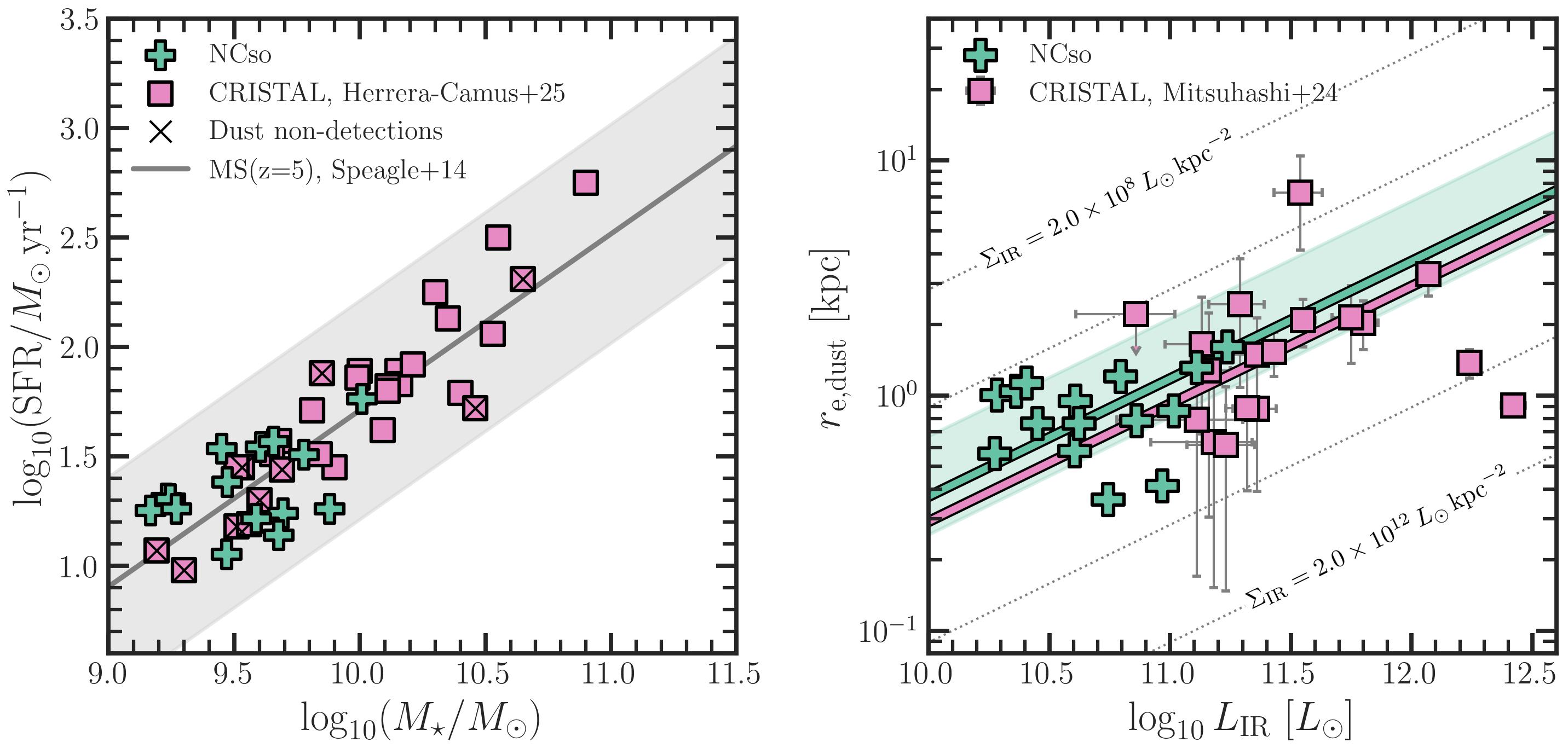}
\caption{
Global physical properties of the 15 massive NCso galaxies.
\textit{Left-hand panel:} Star-forming sequence of the NCso galaxies (green crosses) compared with galaxies from the CRISTAL survey (pink squares).
The solid black line indicates the star-forming main sequence at $z=5$ from \citet{Speagle14}, with the shaded region representing $\pm0.5\,{\rm dex}$.
Black crosses mark CRISTAL galaxies with dust-continuum measurements below the detection threshold (${\rm S/N} < 4$).
\textit{Right-hand panel:} Comparison of the total IR luminosity and effective radius of the dust continuum between the NCso and CRISTAL galaxies.
The coloured solid lines indicate the median IR surface densities $\Sigma_{\rm IR} = L_{\rm IR}/(2\pi r_{\rm e,dust}^2)$, as indicated in the legend.
For reference, we plot the dotted lines indicating loci of constant $\Sigma_{\rm IR}$.
}
\label{fig:Figure2}
\end{figure*}
%%%%%%%%%%%%%%%%%%%%%%%%%%%%%%%%%%%%%%%%%%%%%%%%%%

To provide a comprehensive view of the cold gas ($T<10^4\,{\rm K}$), dust, and SFR distribution in the NCso simulation, Figure  \ref{fig:Figure1} maps the spatial distribution of these physical components in the 15 most massive NCso galaxies. 
The colour-coded contours indicate the intrinsic distribution of these properties directly obtained from the simulation, with arbitrary values.
The intrinsic SFR is computed from the stellar mass formed over the past $100\,{\rm Myr}$.
The background shows the mock JWST/NIRCam composite images generated from the F444W, F277W, and F150W bands, assigned to the red, green, and blue channels, respectively.

The left-hand panel of Figure \ref{fig:Figure2} shows the stellar mass--SFR plane for the NCso and CRISTAL galaxies, together with the scaling relation from \citet{Speagle14}.
For a fair comparison, stellar mass and SFR are estimated using the BAGPIPES SED fitting.
We adopt the same SED models as \citet{Mitsuhashi24}, which were used to estimate the global properties of the CRISTAL galaxies.
We employ the \citet{Calzetti00} dust attenuation law and a delayed-$\tau$ star formation history.
These physical properties are obtained from SED fitting within an aperture of $2R_{90}$, where $R_{90}$ is the radius enclosing $90\%$ of the stellar mass.
We select the 15 most massive NCso galaxies to investigate their dust properties at $z=5$.
Both samples lie on the star-forming main sequence at $z=5$, suggesting that they are a representative population of star-forming galaxies at this epoch, although the CRISTAL galaxies are more massive.

In the right-hand panel of Figure \ref{fig:Figure2}, we compare effective radii of dust-continuum emission $r_{\rm e,dust}$ and $L_{\rm IR}$ between the NCso and CRISTAL galaxies.
We measure the effective radii using circular apertures along randomly selected sightlines.
Each solid line represents the median IR surface density $\Sigma_{\rm IR}(=L_{\rm IR}/(2 \pi r_{\rm e,dust}^2))$ of each population.
\citet{Mitsuhashi24} found a median $\Sigma_{{\rm IR}}$ of $2.0 \times 10^{10}\,L_{\odot}\, {\rm kpc^{-2}}$ for the CRISTAL sample, which is approximately an order of magnitude lower than those of typical DSFGs at $z=2$ ($1.6 \times 10^{11}\, L_{\odot}\, {\rm kpc^{-2}}$) \citep{Tadaki20} and nearly two orders of magnitude lower than that of SMGs at $z = 4\mbox{--}6$ ($1.6 \times 10^{12}\, L_{\odot}\, {\rm kpc^{-2}}$) \citep{Riechers14,DeBreuck14,Hodge15,Gomez-Guijarro18,Casey19,Tadaki20b}. 
NCso galaxies exhibit a median $\Sigma_{\rm IR} = 1.2 \times 10^{10}\,L_{\odot}\, {\rm kpc^{-2}}$, comparable to that of the CRISTAL sample.
This similarity suggests that the two populations share similar dust emission properties, which are distinct from those of other high-redshift observational samples.

The distribution of the NCso galaxies in the $r_{\rm e}$\mbox{--}$L_{\rm IR}$ plane partially overlaps with that of the CRISTAL galaxies and shows similar values of $\Sigma_{\rm IR}$. 
Nevertheless, we find a slight difference in $L_{\rm IR}$ between the two populations.
The NCso galaxies extend only up to $L_{\rm IR} =10^{11.2}\, L_\odot$, while the CRISTAL galaxies are skewed toward higher values, reaching up to $10^{12.4}\, L_{\odot}$. 
This difference may be due to the higher stellar masses of the dust-detected CRISTAL galaxies compared with the NCso galaxies.
This difference in $M_{\star}$ may partly reflect the limited simulation volume.
As can be seen in the left-hand panel of Figure \ref{fig:Figure2}, the CRISTAL galaxies with significant dust continuum detection (${\rm S/N} > 4$) are biased toward higher stellar masses (median, $10^{10.1}\,M_{\odot}$, for dust-detected sources) than the NCso galaxies (median, $10^{9.6}\,M_{\odot}$). 
Since more massive galaxies are more likely to experience efficient chemical enrichment, they can build up higher dust masses, which may contribute to their higher total infrared luminosities.

\subsection{UV and dust spatial distributions}
\label{sec:sub-size_comparison}

\begin{figure}
\includegraphics[width=\columnwidth]{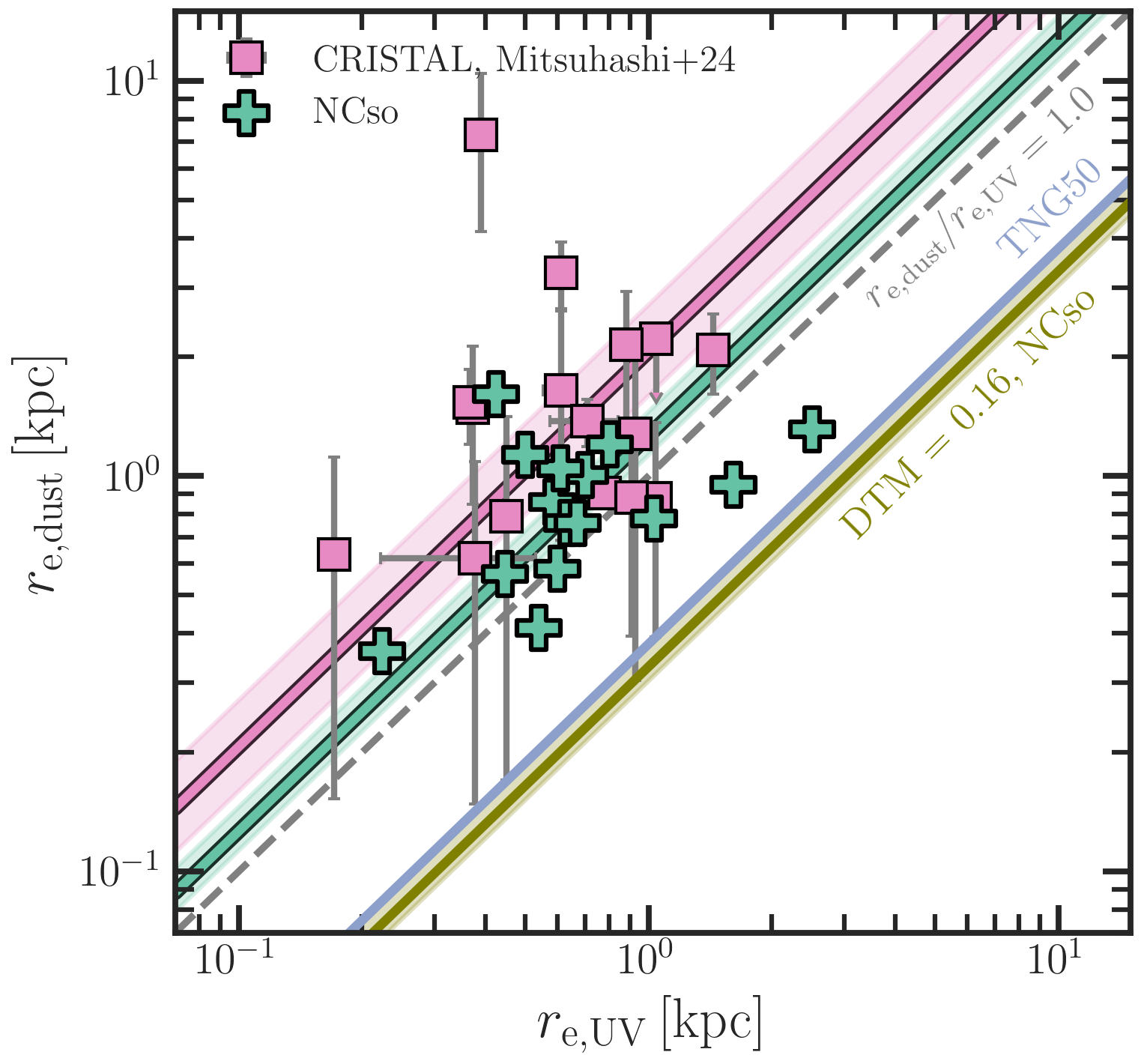}
\caption{
Comparison of the effective radii of UV and dust-continuum emission ($r_{\rm e,UV}$ versus $r_{\rm e,dust}$). 
The solid lines indicate the median size ratios of the NCso and CRISTAL galaxies, with the shaded regions representing the 16th\mbox{--}84th percentiles of the bootstrap distributions obtained from three different sightlines.
The individual data points for the NCso galaxies correspond to measurements from a single randomly selected sightline.
The one-to-one relation, $r_{\rm e,UV} = r_{\rm e,dust}$, is shown by the grey dashed line.
To guide the eye, we also plot the size ratios for TNG50 \citep{Popping22} and the NCso F-DTM model with ${\rm DTM} = 0.16$, as indicated in the figure.
With the live dust model, NCso galaxies have more extended dust-continuum emission than UV emission ($r_{\rm e,dust}/r_{\rm e,UV} \sim 1.3$), consistent with the result of \citet{Mitsuhashi24} for CRISTAL galaxies.
}
\label{fig:Figure3}
\end{figure}

To investigate the spatial distribution of dust in the NCso galaxies, we begin by measuring the effective radii of the UV and dust-continuum emission. 
Figure \ref{fig:Figure3} compares the UV and dust-continuum effective radii with those measured from the CRISTAL galaxies \citep{Mitsuhashi24}. 
To make a fair comparison with observations, we measure the UV effective radius $r_{\rm e,UV}$ from the SKIRT-generated mock images in HST/WFC3 F160W (rest-frame $\lambda_{\rm rest} \sim 2700\, \mbox{\AA}$ at $z = 5$), for which coverage is available for all CRISTAL galaxies.
The dust-continuum effective radius $r_{\rm e,dust}$ is measured from the rest-frame $158\, \rm{\mu m}$ dust continuum image (ALMA Band 7) generated with SKIRT. 
We measure the effective radii using circular apertures along three different random sightlines, and then construct bootstrap size ratios to estimate their uncertainties.
The NCso galaxies exhibit more extended dust distributions than the UV continuum, with median size ratios $r_{\rm e,dust}/r_{\rm e,UV} = 1.3$.
This trend is also seen in the CRISTAL galaxies, although their size ratio is higher (median, $2.1$).

We also find that $r_{\rm e,dust}/r_{\rm e,UV}$ is notably different between the two dust allocation prescriptions: the live dust model (green) and the fixed-DTM model (olive). 
When adopting the live dust model, the dust-continuum emission is more extended than the UV emission. 
In contrast, in the F-DTM model, the dust-continuum emission is more concentrated than the UV emission ($r_{\rm e,dust}/r_{\rm e,UV} <1$). 
The difference in $r_{\rm e,dust}/r_{\rm e,UV}$ can be attributed to the ``DTM cavity'' found by \citet{Byun25} (see their Figure 9). 
Using the \NC\ simulation, they showed that central bulge starbursts induce a local suppression of the DTM in the central regions of galaxies.
This suppression accounts for the significant difference in the morphology index at $z \geq 1.5$.
Likewise, \citet{Venditti23} demonstrated that the spatial distributions of dust and metals can differ in a cosmological simulation with a self-consistent dust evolution model.
In our analysis, the live dust model predicts less dust mass in the central regions and a more extended dust distribution than the F-DTM model.
In the F-DTM model, the assigned dust mass is elevated in the central regions, making these regions optically thick to UV radiation.
Consequently, the observed UV emission extends toward larger radii, thereby increasing $r_{\rm e, UV}$. 
At the same time, the more centrally concentrated dust distribution results in a smaller $r_{\rm e,dust}$, leading to $r_{\rm e,dust}/r_{\rm e,UV} <1$.

Using the TNG50 simulation \citep{Nelson19, Pillepich19}, \citet{Popping22} found comparable size ratios to our F-DTM model, with $r_{\rm e,UV}/r_{\rm e,dust} \sim 2 - 4$ over a stellar-mass range comparable to that of NCso galaxies.
Their dust model follows a fixed DTM similar to that adopted in our F-DTM model.
As can be seen in Figure \ref{fig:Figure3}, the size ratios predicted by the TNG50 and F-DTM models overlap considerably.
These two different cosmological simulations predict similar size ratios; the dust-continuum emission remains more centrally concentrated than the UV emission, in contrast to the CRISTAL results.
Considering this mismatch, the fixed-DTM prescription, in which dust mass simply scales with gas metallicity, may have limitations in describing the high-redshift galaxies that undergo more bursty star formation.
The local dust distribution can vary significantly, suggesting that the spatial distribution of dust within galaxies can significantly alter the UV morphology.
The live dust model, which tracks the dust life cycle and calculates dust abundances on local scales, provides useful insight into the UV and dust morphology.

We also measure the spatial offset between UV and dust continuum. 
The most massive galaxy shows a significant spatial offset ($3.4\,{\rm kpc}$).
The relative distributions of dust and star formation suggest that the spatial offset may be attributed in part to dust attenuation in the central region, since their intrinsic spatial distributions exhibit broadly coherent structure.

%%%%%%%%%%%%%%%%%%%%%%%%%%%%%%%%%%%%%%%%%%%%%%%%%%
%%%%%  [Figure] - [UV-dust size comparison]
%%%%%%%%%%%%%%%%%%%%%%%%%%%%%%%%%%%%%%%%%%%%%%%%%%

\subsection{Global dust obscured star formation}
\label{sec:sub-global obscured fraction}

%%%%%%%%%%%%%%%%%%%%%%%%%%%%%%%%%%%%%%%%%%%%%%%%%%
%%%%%  [Figure] - [Global dust obscured star formation]
\begin{figure*}
\includegraphics[width=\textwidth]{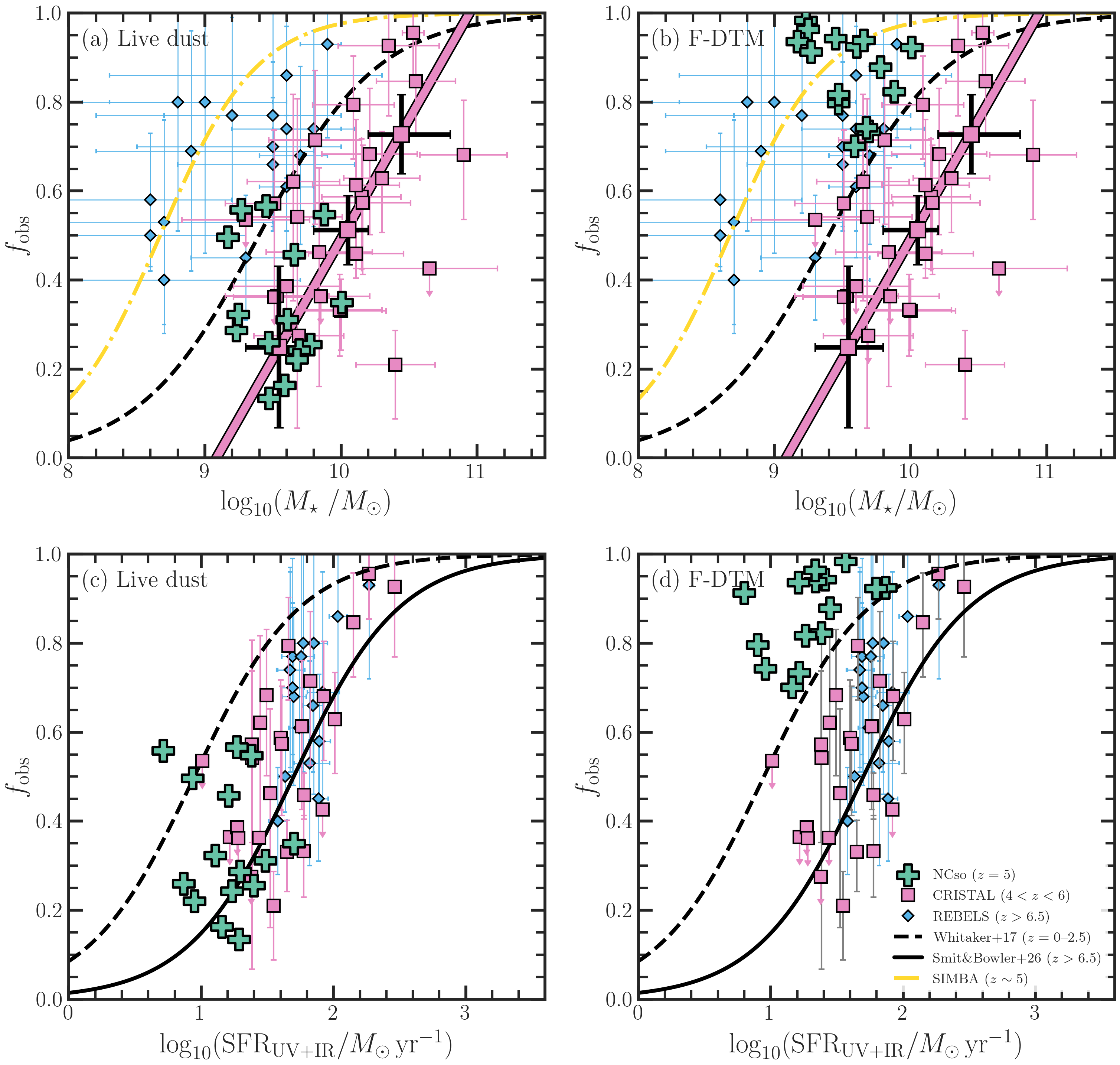}
\caption{
Comparison of the obscured fraction of star formation $f_{\rm obs}={\rm SFR}_{\rm IR}/({\rm SFR}_{\rm IR}+{\rm SFR}_{\rm UV})$ between the NCso galaxies and observational samples. 
\textit{Panel (a) and (b):} $f_{\rm obs}$ as a function of stellar mass for the live dust and F-DTM models, respectively.
Green crosses represent the NCso galaxies, while pink squares represent the CRISTAL galaxies.
For both samples, ${\rm SFR}_{\rm IR}$ is estimated using the FIR SED template of \citet{Bethermin20}.
The pink solid line shows the stacking result for the CRISTAL galaxies from \citet{Mitsuhashi24}.
The black dashed line shows the relation for galaxies at $0<z<2.5$ based on the \citet{Dale&Helou02} template \citep{Whitaker17}.
To compare with a different high-redshift galaxy population observed with ALMA, we also include measurements from the ALMA-REBELS survey at $z>6.5$ from \citet{Bowler24}.
The yellow dash-dotted line shows the relation predicted from the SIMBA simulation from \citet{Zimmerman24}.
\textit{Panel (c) and (d):} $f_{\rm obs}$ as a function of total star formation rate, ${\rm SFR}_{\rm UV} + {\rm SFR}_{\rm IR}$, for the live dust and F-DTM models, respectively.
The black solid line shows the empirical relation derived from stacked measurements of galaxies at $z>6.5$ from \citet{Smit&Bowler26}.
}
\label{fig:Figure4}
\end{figure*}
%%%%%%%%%%%%%%%%%%%%%%%%%%%%%%%%%%%%%%%%%%%%%%%%%%

The combination of UV-based SFR ($\rm SFR_{UV}$) and IR-based SFR ($\rm SFR_{IR}$) has been widely used to estimate the total SFR, as dust attenuation introduces uncertainties into SFR estimates based solely on UV measurements \citep{Hirashita03,Hao11,Kennicutt&Evas12}.
In addition to providing a robust estimate of total SFR, such a hybrid method, which separates the unobscured and obscured components of star formation, has attracted considerable attention.
This is because the relative contribution of the obscured component to the total SFR, $f_{\rm obs} = \rm SFR_{IR} / (SFR_{IR}+SFR_{UV})$, shows a tight correlation with stellar mass, with little evolution in this relation over $0<z<2$ \citep{Whitaker17}.
However, galaxies at higher redshifts are expected to have a different dust content and ISM structures.
This raises the question of how this relation changes at high redshifts.
By examining the redshift evolution of $f_{\rm obs}$ and its dependence on other physical properties, we can gain useful insight into the dust properties of high-redshift galaxies \citep{Whitaker17, Fudamoto20, Inami22, Algera23, Mitsuhashi24}.

%%%%%%%%%%%%%%%%%%%%%%%%%%%%%%%%%%%%%%%%%%%%%%%%%%
%%%%%  [Figure] - [spatially resolved obscured fraction]
\begin{figure*}
\includegraphics[width=\textwidth]{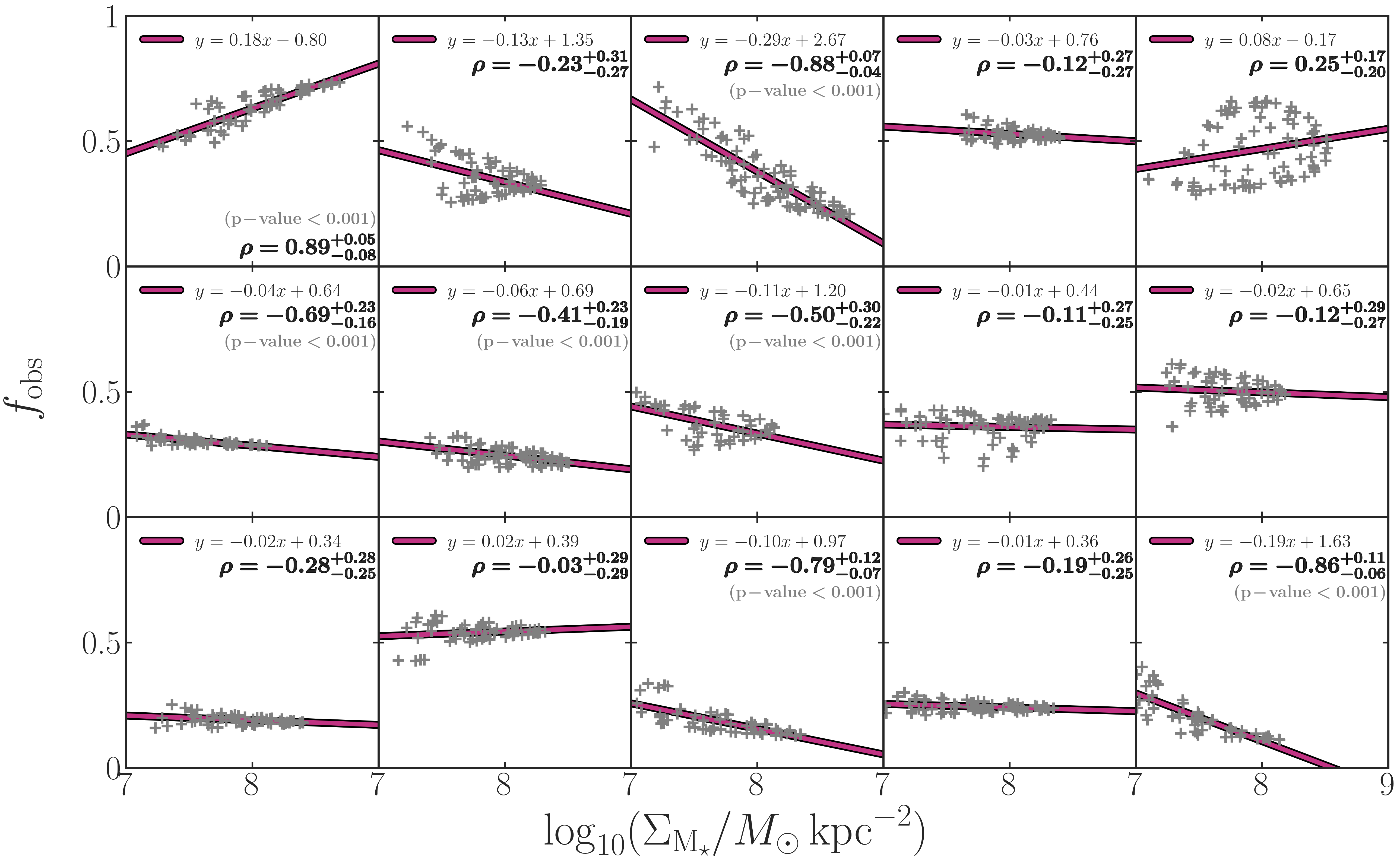}
\caption{
Spatially resolved obscured fraction of star formation, $f_{\rm obs}$, as a function of stellar-mass surface density, $\Sigma_{M_{\star}}$, inferred from the pixel-by-pixel SED fitting for the 15 most massive NCso galaxies.
Each panel corresponds to an individual NCso galaxy.
Grey points represent individual spatial bins of $\sim 0.8\,{\rm kpc}$.
The violet solid line indicates the best-fitting linear relation.
The Spearman rank correlation coefficient, $\rho$, and its $95 \%$ confidence interval are estimated from 10,000 bootstrap resamplings.
The $p$-value is shown only for NCso galaxies with statistically significant correlations ($p <0.001$).
}
\label{fig:Figure5}
\end{figure*}
%%%%%%%%%%%%%%%%%%%%%%%%%%%%%%%%%%%%%%%%%%%%%%%%%%

To estimate the obscured fraction of star formation $f_{\rm obs}$, we derive the UV luminosity ($L_{\rm UV}$) from JWST/NIRCam F115W images ($\lambda_{\rm rest} \sim 1900\, \mbox{\AA}$ at $z \sim 5$). Again, we employ the ALMA band 7 dust continuum flux ($\lambda_{\rm rest} \sim 158\, {\rm \mu m}$ at $z \sim 5$) to convert the monochromatic flux to total infrared luminosity $L_{\rm IR}$. The total SFR can be written as
\begin{equation}
\begin{split}
{\rm SFR}_{\rm tot} = {\rm SFR}_{\rm UV} + {\rm SFR}_{\rm IR} =  \kappa_{\rm UV} L_{\rm UV} + \kappa_{\rm IR} L_{\rm IR}
\end{split}
\end{equation}
where $\kappa_{\rm UV} = 1.47\times10^{-10} M_{\odot}\,{\rm yr}^{-1}\, L_{\odot}^{-1}$, and $\kappa_{\rm IR} = 1.02\times10^{-10}\,M_{\odot}\,{\rm yr}^{-1}\,L_{\odot}^{-1}$ \citep{Madau&Dickinson14}.

Figure \ref{fig:Figure4} (panel-a) shows the dependence of $f_{\rm obs}$ on stellar mass $M_{\star}$. \citet{Mitsuhashi24} find a positive correlation between $f_{\rm obs}$ and $M_{\star}$ for the CRISTAL galaxies and suggest a possible redshift evolution compared to local galaxies \citep{Whitaker17} at fixed $M_{\star}$. 
The NCso galaxies have $f_{\rm obs}$ values compatible with the CRISTAL observations and broadly follow the stacked CRISTAL relation (pink solid line), with a median $\Delta f_{\rm obs} = 0.052$ relative to the relation.
This agreement suggests that our live dust modelling offers a reliable characterisation of the dust-obscured component at this epoch ($4<z<6$).
Although the NCso galaxies constitute a $z=5$ sample, corresponding to an epoch when dust mass is being built up, their median $f_{\rm obs}$ is $0.31$, representing a non-negligible contribution to the total SFR. 
This supports the conclusion that a substantial obscured component can leave an imprint on estimates of the SFR density (e.g., \citealp{Algera23}).
Therefore, the obscured fraction should be carefully explored when investigating galaxy properties at $z>4$.

Using the SIMBA simulation, which includes a live dust model, \citet{Zimmerman24} presented the first detailed study of the evolution of $f_{\rm obs}$ in a cosmological hydrodynamic simulation. 
They discussed the impact of dust mass and star-dust geometry on $f_{\rm obs}$.
At $z\sim5$, the $f_{\rm obs}$--$M_{\star}$ relation inferred from the SIMBA simulation (yellow dot-dashed line) lies above our results at a given $M_{\star}$.
They also compared the predicted global obscured fractions across different theoretical models.
By comparing the obscured fractions between simulations, they suggest that models with different DTM assumptions can converge toward similar global obscured fractions.
This may indicate that not only the total dust mass but also the star-to-dust geometry can significantly affect the obscured fraction.

A comparison of the global obscured fractions predicted by live dust and F-DTM models highlights the importance of star-to-dust geometry in determining the global obscured fraction.
As shown in Figure \ref{fig:Figure3}, we find a substantial difference in the spatial dust distributions between the two models.
When a fixed DTM is adopted in the radiative-transfer calculation to account for dust attenuation, the resulting behaviour of $f_{\rm obs}$ as a function of $M_{\star}$ differs significantly from that obtained with the live dust model. 
Again, we note that our adopted fixed DTM value of 0.16 is motivated by the redshift-dependent relation of \citet{Vogelsberger20}, which was derived by comparing simulated UV luminosity functions from the IllustrisTNG simulation suite with observations.
Figure \ref{fig:Figure4} (panel-b) shows that the F-DTM model exhibits higher $f_{\rm obs}$ at a given stellar mass than the CRISTAL sample, implying that the dust attenuation in the F-DTM model does not adequately represent that of star-forming main-sequence galaxies at this epoch.

In addition to the $f_{\rm obs}\mbox{--}M_{\star}$ relation, the relation between $f_{\rm obs}$ and the total star formation rate, ${\rm SFR}_{\rm UV+IR}$ provides further information on dust obscuration (panel-c).
Based on the ALMA compilation samples \citep{Algera23, Ciesla25}, \citet{Smit&Bowler26} presented a functional form relating $f_{\rm obs}$ to ${\rm SFR}_{\rm UV + IR} $ (black solid line).
As in the $f_{\rm obs}\mbox{--}M_{\star}$ relation, we find a clear redshift evolution of the obscured fraction relative to galaxies at lower redshifts ($0<z<2.5$).
While the REBELS and CRISTAL galaxies occupy distinct regions in the $f_{\rm obs}$--$M_{\star}$ plane, their distributions substantially overlap in the $f_{\rm obs}$--${\rm SFR}_{\rm UV+IR}$ plane.
This implies that studying the obscured fraction in relation to both stellar mass and total star formation rate is crucial for a robust comparison of high-redshift galaxy samples.

NCso galaxies broadly follow the trend observed in CRISTAL galaxies.
In contrast, the F-DTM run exhibits a higher $f_{\rm obs}$ at a given total star formation rate.
Its distribution is inconsistent with the other high-redshift galaxy populations, suggesting that a fixed DTM assumption may not adequately describe the dust properties of high-redshift galaxies. 

\subsection{A resolved view of dust obscured star formation}
\label{sec:sub-resolved obscured fraction}

%%%%%%%%%%%%%%%%%%%%%%%%%%%%%%%%%%%%%%%%%%%%%%%%%%
%%%%%  [Figure] - [slope distribution]
\begin{figure}
\includegraphics[width=\columnwidth]{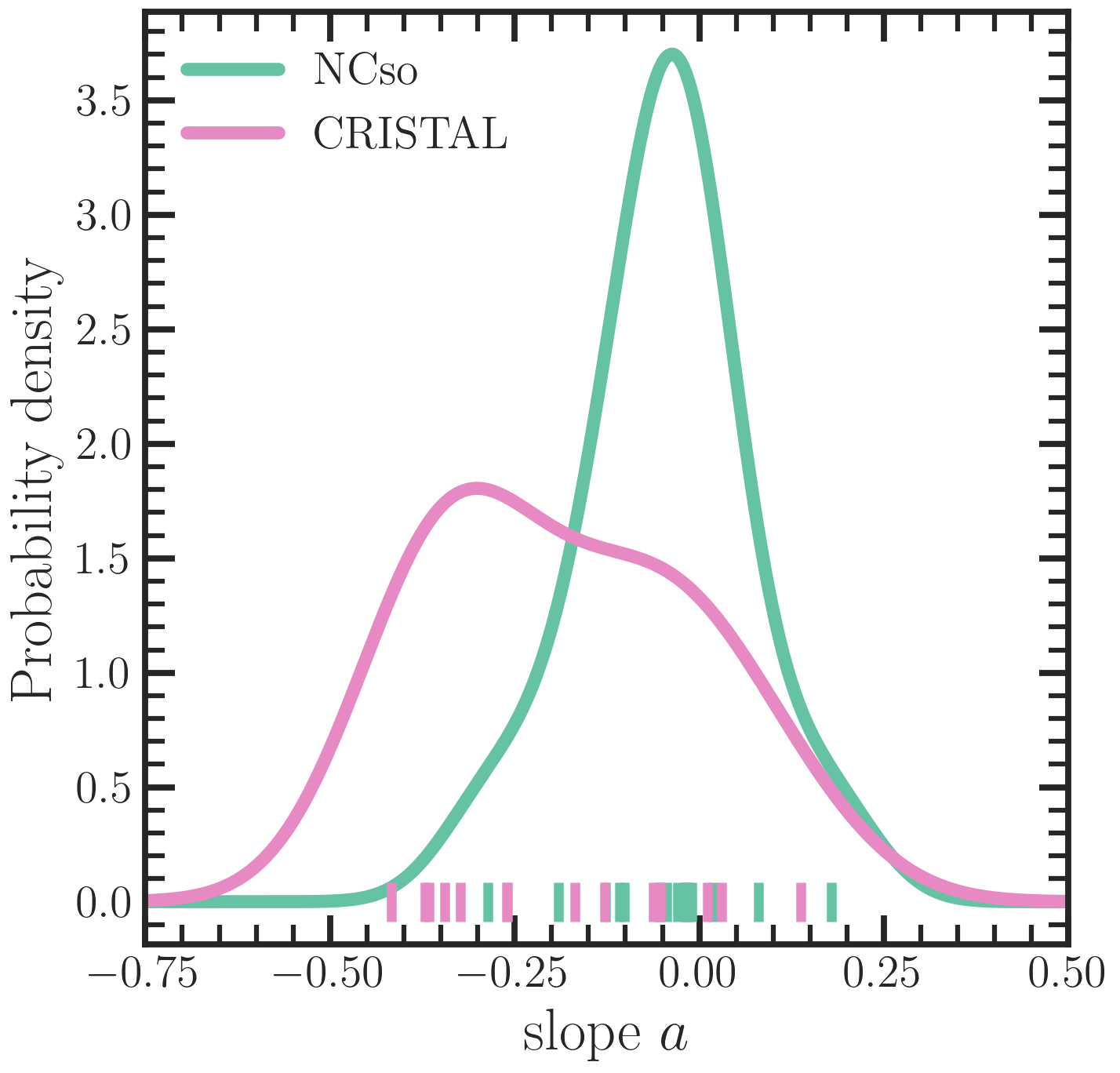}
\caption{
Distribution of the slopes, $a$, of the resolved $f_{\rm obs}$--$\Sigma_{M_{\star}}$ relation for the NCso and CRISTAL galaxies.
$\Sigma_{M_{\star}}$ is inferred from pixel-by-pixel SED fitting.
The solid lines show the kernel density estimates (KDEs) for each population using Silverman's bandwidth, as indicated in the legend.
The vertical ticks along the bottom indicate the individual galaxy measurements.
The slopes are measured using spatial bins within 5 kpc of the galaxy centre.
}
\label{fig:Figure6}
\end{figure}
%%%%%%%%%%%%%%%%%%%%%%%%%%%%%%%%%%%%%%%%%%%%%%%%%%

In the previous subsection, we presented an integrated view of dust-obscured star formation to investigate the overall dust properties of galaxies. 
However, using spatially resolved $\sim 0.5\mbox{--}1\,{\rm kpc}$ maps of dust emission from the ALMA-CRISTAL survey, \citet{Li24} found that central regions with high stellar-mass surface densities exhibit less obscured star formation. 
This behaviour contrasts with the global relation between the obscured fraction and stellar mass, in which more massive galaxies tend to have higher $f_{\rm obs}$.
The distinct behaviour of $f_{\rm obs}$ on sub-kpc scales suggests that local physical processes play an important role in shaping the spatial distributions of star formation and dust within galaxies.
We expect that spatially resolved measurements of $f_{\rm obs}$ provide complementary information on the spatial distribution of dust in high-redshift galaxies.
We perform the same analysis for the NCso galaxies and compare the results with those for the CRISTAL galaxies.

To enable a direct comparison with spatially resolved observational studies, we homogenise the spatial resolution of our mock images by matching both the pixel scale and point spread function (PSF) to those of the ALMA Band 7 synthesised beam.
The adopted beam size is $0.5''(\sim 3.2\,{\rm kpc})$, and the pixel scale is $\sim0.12''$, corresponding to $\sim 0.8\,{\rm kpc}$ at $z=5$.  
These spatial-resolution parameters follow those used by \citet{Li24} in their spatially resolved SED-fitting analysis of the ALMA-CRISTAL survey.
To ensure consistent spatial information across all filters, we apply the same image-processing scheme to all filter images prior to SED fitting.
We include only pixels with $\chi^2/N_{\rm filter} \leq 1.5$, where $N_{\rm filter}$ is the number of filters used in the SED fitting.

In Figure \ref{fig:Figure5}, we plot the spatially resolved obscured fraction $f_{\rm obs}$ as a function of stellar-mass surface density $\Sigma_{M_{\star}}$ for the individual NCso galaxies viewed along the random sightlines.
We add Gaussian noise such that the integrated ALMA Band 7 flux has a signal-to-noise ratio (S/N) of $10$, and only pixels with ${\rm S/N} >1$ are included.
The $\Sigma_{M_{\star}}$ is estimated from SED fitting, as described in Section \ref{sec:sub-SED}. 
To quantify the correlation within each galaxy, we calculate the Spearman rank correlation coefficient $\rho$, and estimate its $95\%$ confidence interval using 10\,000 bootstrap resamplings. 
We consider correlations with a $p$-value of $p<0.001$ to be statistically significant.
Of the 15 galaxies, only one galaxy shows a prominent positive correlation between $f_{\rm obs}$ and $\Sigma_{\rm M_{\star}}$ ($\rho = 0.86$ and $p< 0.001$).
In contrast, four galaxies show statistically significant negative correlations, while the remaining galaxies show no statistically significant correlation between these two properties.
Overall, NCso galaxies therefore show little evidence for the positive $f_{\rm obs}$--$\Sigma_{M_{\star}}$ relation expected from the integrated scaling relation.
This behaviour is qualitatively consistent with the dust-to-UV size ratios, as discussed in Section \ref{sec:sub-size_comparison}.
The dust-continuum emission extends to larger radii than the UV emission, where $\Sigma_{M_{\star}}$ is lower, resulting in a flat or negative relation on resolved scales. 
Note again that the flat or negative correlation between these properties is related to the ``DTM cavity'' in the central regions of NCso galaxies. 
Local starbursts reduce the central dust abundance at a given stellar-mass surface density, thereby producing a relative deficit of dust toward the galaxy centre.
The ``DTM cavity'' may be a physical origin for the ``dust deficit'' proposed by \citet{Li24} as a possible explanation for the negative $f_{\rm obs}$ and $\Sigma_{M_{\star}}$ relation.
We note that \citet{Li24} find galaxies with flat or positive correlations, which could indicate variation among galaxies in the resolved $f_{\rm obs}$--$\Sigma_{M_{\star}}$ relation.
Although not shown here, we also find a similar relation between the $f_{\rm obs}$ and star formation rate density for individual galaxies.
We find no clear positive correlation between the two quantities.

In Figure \ref{fig:Figure6}, we plot the slopes of the resolved $f_{\rm obs}$--$\Sigma_{M_{\star}}$ relations for the NCso and CRISTAL galaxies to compare their spatial distributions of dust relative to the stellar component.
$\Sigma_{M_{\star}}$ is inferred from pixel-by-pixel SED fitting.
For the CRISTAL galaxies, we measured the slopes for 14 galaxies presented in \citet{Li24} (See their Figure 4).
The distributions are shown as kernel density estimates using Silverman's bandwidth.
Because dust emission can extend asymmetrically toward a galaxy's outer regions, the measured slope can be sensitive to a small number of outer spatial bins.
Such outer bins may not be representative of the characteristic spatial dust distribution of a galaxy.
We therefore measure the slope only within $5\, \rm kpc$ from the galaxy centre.

Both CRISTAL and NCso galaxies show little evidence for a positive correlation between $f_{\rm obs}$ and $\Sigma_{M_{\star}}$, although their slope distributions peak at somewhat different values.
For the NCso galaxies, $f_{\rm obs}$ remains fairly constant over a wide range of $\Sigma_{M_{\star}}$, resulting in a slope distribution that peaks at $a\sim 0$.
In contrast, the slope distribution of the CRISTAL galaxies peaks at $a \sim -0.3$, indicative of an overall negative relation.

Given that the global obscured fractions of the two populations are broadly comparable, the difference in their resolved trend is unlikely to be driven by an excess or deficit of total dust obscuration in the NCso galaxies.
Instead, the paucity of the NCso galaxies showing a negative relation may be associated with differences in the spatial distribution of dust.
NCso galaxies tend to have relatively low $f_{\rm obs}$ in regions of low $\Sigma_{M_{\star}}$. 
This may indicate that, toward lower $\Sigma_{M_{\star}}$, $M_{\rm dust}/M_{\star}$ is lower in NCso galaxies than in the observed CRISTAL galaxies.

As will be shown in Section \ref{sec:sub-global dust temperature}, even after accounting for uncertainties in the determination of dust mass and dust temperature, $M_{\rm dust}/M_{\star}$ in NCso galaxies remains somewhat lower than that of the ALPINE sample. 
From the perspective of dust modelling, there may still be room for improvement in the adopted prescriptions to increase $M_{\rm dust}/M_{\star}$.
In particular, the growth of silicate dust grains is limited by the adopted grain stoichiometry, $\rm{MgFeSiO_4}$.
This forces the constituent gas-phase elements to adhere to the grains in fixed proportions.

\subsection{Global dust temperature}
\label{sec:sub-global dust temperature}

As we discussed in Section \ref{sec:sub-infrared lumionsity}, spatially resolved studies of CRISTAL galaxies rely on single-band FIR observations since obtaining multi-wavelength FIR observations is challenging.
In particular, large high-redshift galaxy surveys, such as ALPINE, CRISTAL, REBELS, infer $L_{\rm IR}$ from limited FIR wavelength coverage by adopting a fixed FIR SED shape.
For our comparison with CRISTAL galaxies, we have thus far adopted the same FIR SED template to avoid introducing systematic differences arising from different assumptions about the dust temperature.
The adopted best-fit FIR SED, derived from stacked fluxes, is based on the main-sequence galaxies with ${\rm SFR} >10\,{M_{\odot}}\,{\rm yr}^{-1}$ from \citet{Bethermin20}, which corresponds to a dust temperature of $T_{\rm dust} \sim 42\,{\rm K}$.

Assuming a fixed FIR SED is effectively the only way to infer $L_{\rm IR}$ when only a single FIR band is available, because single-band flux measurements cannot constrain the shape or peak of the FIR SED, and $T_{\rm dust}$.
Nevertheless, the approach has an inherent limitation: $T_{\rm dust}$ of individual galaxies may differ from what is assumed. 
\citet{Bethermin20} pointed out that stacked SEDs can be subject to selection effects and may reflect the averaged characteristics of the underlying galaxy population. 
In this context, they argued that the SED template ($T_{\rm dust}$ and $\beta$) may not be the final answer for characterising individual galaxies.
For example, a minor increase in dust temperature from $45\,{\rm K}$ to $50\,{\rm K}$ would increase $L_{\rm IR}$ by approximately a factor of 2 ($L_{\rm IR} \propto T_{\rm dust}^{4+\beta} \approx 2$, for $\beta = 1.8$). 
Systematic differences in dust temperatures between the two populations may introduce additional complexity when comparing their dust properties.
Therefore, it is important to examine the $T_{\rm dust}$ distribution of NCso galaxies to evaluate the fixed FIR SED assumption adopted in our comparison with CRISTAL.

Our SKIRT simulations self-consistently calculate dust heating and provide the well-sampled mock FIR SEDs.
This allows us to derive $T_{\rm dust}$ for each galaxy and examine how it differs from the assumed value.
In this subsection, we first focus our attention on the distribution of global dust temperatures in the NCso galaxies and compare it with that observed in the ALPINE sample, the parent sample of the CRISTAL survey.

The importance of accurately characterising dust temperatures is increasingly recognised.
Dust temperatures can be defined in several ways, each probing different aspects of the dust temperature distribution.
Luminosity-weighted dust temperatures are more closely related to $T_{\rm dust}$ inferred from SED fitting or the peak wavelength of FIR emission, while mass-weighted dust temperatures better trace the colder dust component.
Consequently, estimated dust temperatures can differ substantially depending on the adopted definition.
For example, luminosity-weighted dust temperatures are typically higher than mass-weighted temperatures \citep{Liang19, Sommovigo20, Vijayan22}.
Given that inferred dust masses are sensitive to the assumed dust temperature, as discussed for the ALPINE galaxies \citep{Pozzi21, Sommovigo22, DiCesare23}, adopting a definition consistent with that used in observational studies is essential for a meaningful comparison.

To derive dust temperatures of the NCso galaxies, we assume a single-temperature, optically thin modified blackbody (MBB) function following the methodology described by \citet{Sommovigo21}. 
We derive the MBB-fitted dust temperature $T_{\rm dust}$ and dust mass $M_{\rm dust}$ of galaxies using dust continuum fluxes detected in multiple ALMA bands. 
In this framework, the dust continuum flux $F_{\nu}$ at frequency $\nu$ is given as
\begin{equation}
\begin{split}
F_{\nu,{\rm obs}} = (1+z)\frac{M_{\rm dust} \kappa_{\nu}}{D_{L}^2}[B_{\nu}(T_{\rm dust}(z)) - B_{\nu}(T_{\rm CMB}(z))]
\end{split}
\end{equation}
where $B_{\nu}$ is the Planck function, $D_{\rm L}$ is the luminosity distance at the galaxy redshift, and $\kappa_{\nu}$ is the frequency-dependent dust opacity, modelled as $\kappa_{\nu} = \kappa_{\star}(\nu/\nu_{\star})^{\beta}$. 
The cosmic microwave background (CMB) temperature evolves as $T_{\rm CMB}(z) = (1+z)T_{\rm CMB,0}$.
Here, $T_{\rm CMB,0} = 2.73\,{\rm K}$.
We adopt $\kappa_{\star}=10.41\,{\rm cm^2\,g^{-1}}$, $\nu_{\star} = 1900\,{\rm GHz}$, and a dust emissivity index $\beta = 2.03$ \citep{Sommovigo22}.

The limited availability of multi-band FIR dust continuum observations makes it difficult to infer $T_{\rm dust}$ and $M_{\rm dust}$ simultaneously. 
Despite this limitation, follow-up observations and alternative approaches have been used to constrain dust properties.
For example, \citet{Faisst20} showed that, for two sources in the ALPINE sample, the inferred $T_{\rm dust}$ is consistent with the stacked FIR SED template of \citet{Bethermin20}, based on ALMA Band 6 and 8 observations ($\lambda_{\rm rest} =200\,\rm \mu m$ and $110\,{\rm \mu m}$, respectively). 
In a complementary approach, \citet{Sommovigo22} showed that the ALPINE sample is well represented by stacked SEDs using an alternative method that combines the dust continuum flux with [\ion{C}{ii}] line luminosity. 
\citet{Sommovigo21} validate this approach by showing that the inferred $T_{\rm dust}$ can be recovered with an uncertainty less than $20\%$ compared to the dust temperature derived from SED fitting. 
Using these observational constraints, we examine whether the NCso galaxies are representative of high-redshift galaxy population ($4<z<6$) in terms of dust temperature $T_{\rm dust}$ and dust mass $M_{\rm dust}$.

%%%%%%%%%%%%%%%%%%%%%%%%%%%%%%%%%%%%%%%%%%%%%%%%%%
%%%%%  [Figure] - [dust temperature - dust-to-stellar mass ratio]
\begin{figure}
\includegraphics[width=\columnwidth]{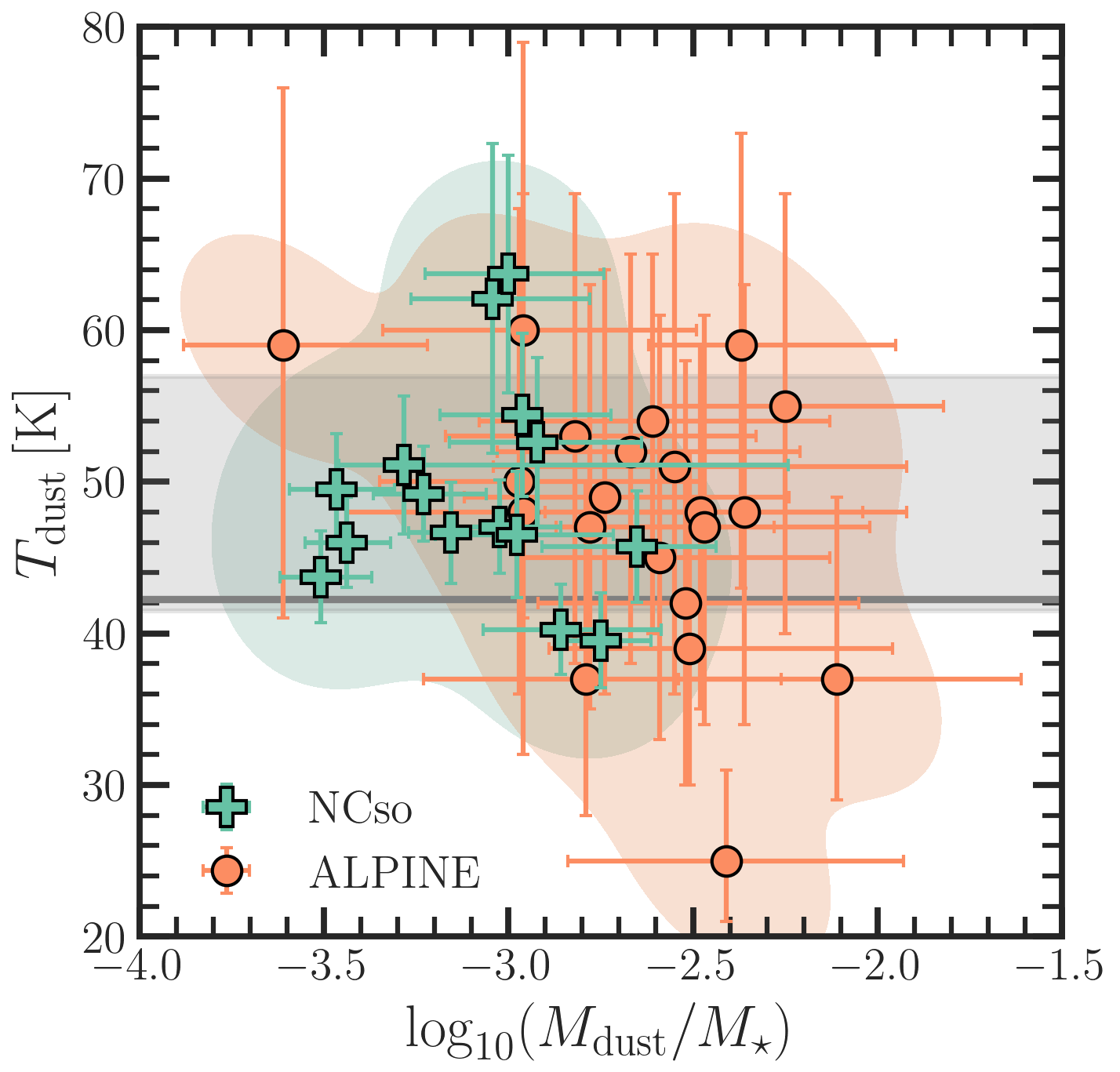}
\caption{
Comparison of MBB-fitted dust temperature, $T_{\rm dust}$, and dust-to-stellar mass ratio, $M_{\rm dust}/M_{\star}$, between the NCso and ALPINE galaxies, as indicated in the legend.
The NCso values are obtained by fitting an optically thin modified blackbody (MBB) function to the ALMA Band 6, 7, 8, and 9 fluxes. 
The ALPINE values are derived using a method that combines the single-band dust-continuum and [\ion{C}{ii}] line emission \citep{Sommovigo22}.
The coloured shaded regions show the 2D Gaussian kernel density estimates (KDEs) of the NCso and ALPINE distributions in the $T_{\rm dust}$\mbox{--}$M_{\rm dust}/M_{\star}$ plane, respectively.
The grey shaded region indicates the range of dust temperatures inferred from the stacked SEDs of \citet{Bethermin20} for galaxies with ${\rm SFR}>10\,M_{\odot}\,{\rm yr}^{-1}$ and ${\rm SFR}>100\,M_{\odot}\,{\rm yr}^{-1}$ at $z=4\mbox{--}5$.
The grey solid line denotes the dust temperature of the SED template adopted in our analysis.
}
\label{fig:Figure7}
\end{figure}
%%%%%%%%%%%%%%%%%%%%%%%%%%%%%%%%%%%%%%%%%%%%%%%%%%

Following the methodology of \citet{Bakx21}, who test dust temperature estimates from [\ion{C}{ii}] emission and dust continuum observations for a galaxy at $z\sim7$, we use ALMA band 9, 8, 7, and 6 observations for traditional SED fitting to simultaneously constrain $T_{\rm dust}$ and $M_{\rm dust}$.

Figure \ref{fig:Figure7} shows the MBB-fitted dust temperature as a function of the dust-to-stellar mass ratio.
The grey shaded region indicates the range of dust temperatures inferred from the stacked sources in \citet{Bethermin20}, using different SFR cuts (${\rm SFR}>10\,M_{\odot}\,{\rm yr^{-1}}$ and ${\rm SFR}>100\,M_{\odot}\,{\rm yr^{-1}}$ at $z=4-5$). 
The predicted dust temperatures for the NCso galaxies (median, $47\,{\rm K}$) closely match those of the ALPINE galaxies (median, $48\,{\rm K}$).
Both populations also show reasonable agreement with the stacked-SED-based estimates (grey shaded region), supporting the validity of adopting the stacked SED in our analysis.
The observed discrepancy in dust properties is therefore unlikely to be driven by differences in dust temperature between the two populations.

It should be noted, however, that the dust temperatures of NCso and ALPINE galaxies are derived using different methods.
For the NCso galaxies, $T_{\rm dust}$ is derived from FIR SED fitting, whereas for the ALPINE galaxies, it is estimated by combining a single-band dust-continuum measurement with [\ion{C}{ii}] line emission.
This comparison therefore encapsulates uncertainties arising from these methodological differences.
In addition, the paucity of massive galaxies ($M_{\star} >10^{10}\,M_{\odot}$) restricts our exploration of dust temperatures toward higher stellar masses.

This figure allows us to characterise not only the dust temperature distribution but also the build-up of dust mass at $z\sim5$.
$M_{\rm dust}$ is inferred from MBB fitting, while $M_{\star}$ is estimated from SED fitting.
NCso galaxies show a slightly lower $M_{\rm dust}/M_{\star}$ than the ALPINE galaxies ($\log_{10}(M_{\rm dust}/M_{\star})=-3.0$ versus $-2.6$), potentially indicating limited dust production in our model.
Using the NCso galaxies, a detailed study of the dust depletion factor by \citet{Jang26} suggests that the fixed stoichiometry of $\rm{MgFeSiO_4}$ may limit silicate dust growth in the early Universe.
Together with our analysis of the spatially resolved obscured fraction in Figure \ref{fig:Figure6}, these results suggest that the current dust prescription has room for improvement, particularly in increasing the dust mass in the outer regions with correspondingly low $\Sigma_{M_{\star}}$.

\subsection{The impact of dust temperature on resolved dust obscuration}
\label{sec:sub-dust temperature}

%%%%%%%%%%%%%%%%%%%%%%%%%
%%%%%  [Figure] - [A resolved dust temperature]
\begin{figure}
\includegraphics[width=\columnwidth]{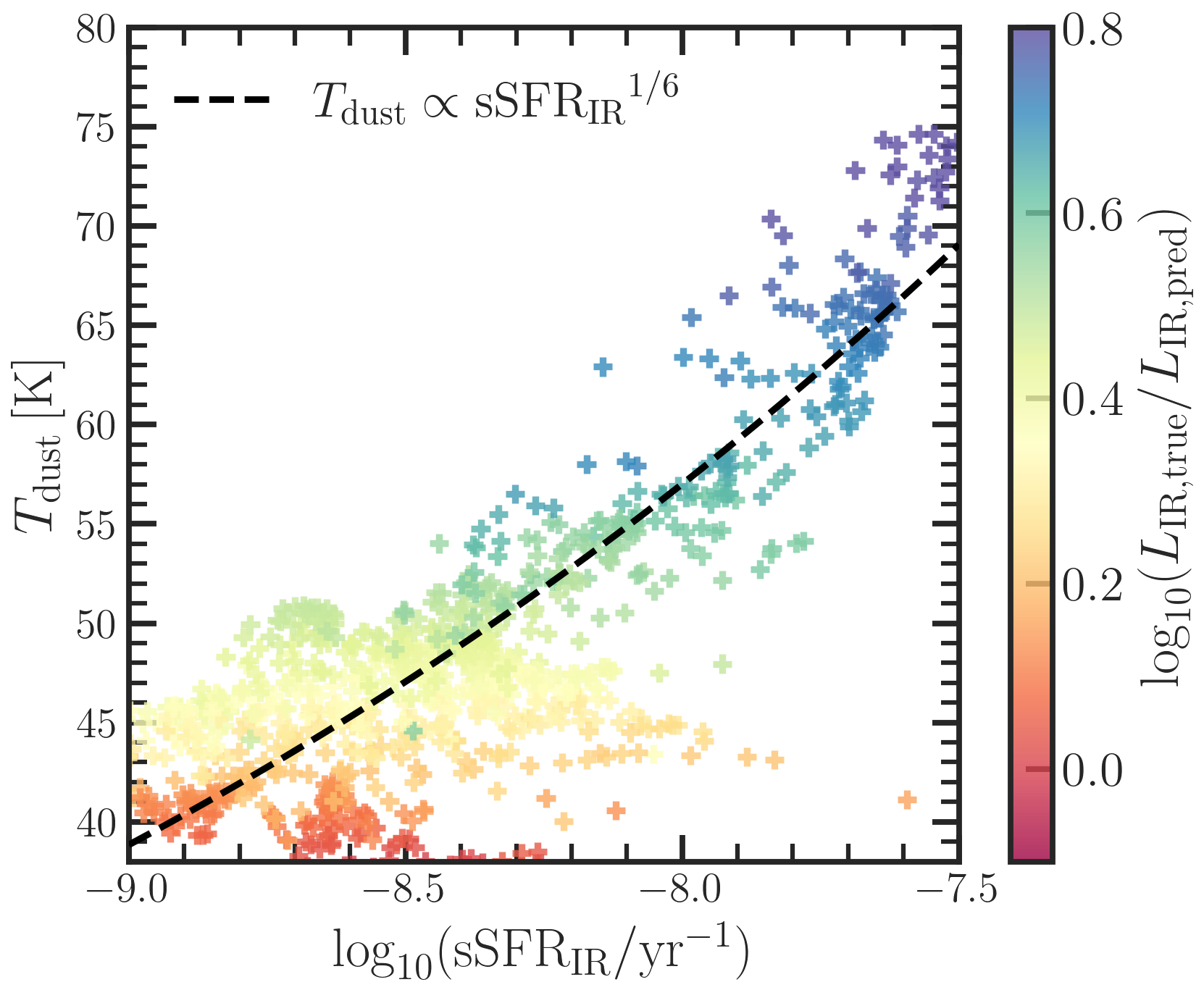}
\caption{
MBB-fitted dust temperature, $T_{\rm dust}$, as a function of specific star formation rate (sSFR) for all spatial bins of the NCso galaxies.
The points are colour-coded by the ratio between IR luminosity inferred from the intrinsic SED and that derived from the ALMA Band 7 flux using a fixed FIR SED template, $\log_{10}(L_{\rm IR, true}/L_{\rm IR, pred})$.
The black dashed line indicates the expected scaling relation, $T_{\rm dust} \propto {\rm sSFR_{IR}}^{1/6}$.
}
\label{fig:Figure8}
\end{figure}
%%%%%%%%%%%%%%%%%%%%%%%%%

Another important relation for investigating dust temperature is the $T_{\rm dust}\mbox{--}{\rm sSFR}$ relation.
The relation has been widely used to characterise the dust temperatures of galaxies in both simulations and observations \citep{Liang19,Shen22, Schreiber18}.
Physically, the relation can be understood in terms of energy balance between absorbed and re-emitted energy.
For an optically thin modified blackbody (MBB) function, the relation is given by \citep{Magnelli14, Ma19} 
\begin{equation}
T_{\rm dust} \propto \left( \frac{L_{\rm IR}}{M_{\rm dust}}\right)^{1/(4+\beta)} 
\propto \left( \frac{\rm sSFR_{IR}}{M_{\rm dust}/M_{\star}}\right)^{1/(4+\beta)}\, .
\end{equation}

Extending such an analysis to spatially resolved scales can provide further insight into the dust properties within galaxies.
Since $T_{\rm dust}$ is closely related to local star formation activity, its spatial variation may provide clues to variations in $M_{\rm dust}/M_{\star}$.
Based on the FIRE-2 simulation, \citet{Cochrane19} argued that accurately determining the spatial distribution of dust temperature helps us study both dust and young stellar populations.
However, such analyses remain observationally challenging because of the difficulty in reliably determining dust temperature on resolved scales.
The varying PSFs across different ALMA bands and the limited spatial resolution of current observations make it difficult to recover FIR SEDs for individual spatial bins.
As part of these efforts to constrain dust properties on resolved scales, \citet{Villanueva24} investigated spatial variations of dust temperature through dedicated ALMA Band 9, 8, 7, and 6 observations of three distinct components within the complex structure of CRISTAL-22.
Nevertheless, the multi-band FIR observations remain difficult to obtain for large galaxy samples.
In this section, we study the $T_{\rm dust}\mbox{--}{\rm sSFR}$ relation on spatially resolved scales to characterise variations in local dust properties within galaxies.

Figure \ref{fig:Figure8} shows the dust temperature as a function of the IR-based specific star formation ($\rm sSFR_{IR}$) for all spatial bins in the NCso galaxies.
The $\rm sSFR_{IR}$ is defined as ${\rm SFR_{IR}}/M_{\star}$, where $\rm sSFR_{IR}$ is inferred from the true IR luminosity and stellar mass $M_{\star}$ obtained from SED fitting.
Each data point is colour-coded by the ratio between $L_{\rm IR,true}$, derived from the fully sampled FIR SED, and $L_{\rm IR,pred}$, inferred using the fixed FIR SED template, $L_{\rm IR, true}/L_{\rm IR, pred}$.
The adopted conversion factor of $0.133$ between the monochromatic luminosity, $\nu L_{158\,{\rm  \mu m}}$, and the $L_{\rm IR, pred}$ is valid at $T_{\rm dust} \sim 40\,{\rm K}$.
When examining the spatial variation of $T_{\rm dust}$, we find that $T_{\rm dust }$ reaches up to $\sim 75\,{\rm K}$, causing $L_{\rm IR, pred}$ to underestimate $L_{\rm IR, true}$ by up to a factor of six.

We find that dust temperatures increase with increasing $\rm sSFR_{IR}$.
This trend suggests that dust reaches higher temperatures in regions with harder and stronger radiation fields.
For $\beta=2$, the relation is given by $T_{\rm dust} \propto {\rm sSFR_{IR}}^{1/6}$, assuming that $M_{\rm dust}/M_{\star}$ remains nearly constant.
Our spatially resolved measurements span a wide range of $-9.0 \lesssim \log_{10}{\rm sSFR_{IR}} \lesssim -7.5$, and generally follow this scaling relation over the range. 
This behaviour suggests that $M_{\rm dust}/M_{\star}$ does not vary strongly across the spatially resolved regions.

\section{Summary and Conclusions}
In this study, we use the \NC\ spin-off cosmological hydrodynamic simulation \citep{Jang26}, which self-consistently calculates dust production and destruction, as well as size evolution, to investigate the dust properties of galaxies and their spatial distributions.
We focus on the ALMA-CRISTAL sample \citep{Herrera-Camus25}, which provides a comprehensive view of the spatial distributions of dust, stars, and gas in galaxies at $z>4$.
To make a fair comparison between the simulation and observation, we generate mock SEDs through the Monte Carlo radiative transfer code, SKIRT \citep{Camps&Baes20}.
We then conduct a rigorous comparison of observable dust properties by applying the same observational setups to simulated galaxies.
Our main results can be summarised as follows.

\begin{enumerate}
    \item In our large-scale cosmological zoom-in simulation, we reproduce main-sequence star-forming galaxies and their dust properties through the live dust model.
    Their relatively low IR luminosities and extended dust emission distributions distinguish them from more extreme, bursty star-forming populations, such as SMGs and DSFGs.

    \item The dust emission of galaxies in our live dust model is more extended than the UV emission. The median dust-to-UV size ratio of the NCso galaxies is $1.3$, showing qualitative agreement with the value of $2.1$ measured for the CRISTAL galaxies \citep{Mitsuhashi24}. 
    The dust-to-UV size ratio depends strongly on the adopted dust prescription, with clear differences between the live dust and fixed DTM (dust-to-metal mass ratio) models.
    This comparison reveals the fact that the adopted dust allocation recipe has a significant impact on UV and dust morphology. 
    Consequently, it is important to use live dust models to reliably investigate the morphologies of high-redshift galaxies.

    \item The integrated obscured fractions of the NCso galaxies broadly agree with those of the CRISTAL galaxies.
    In addition, NCso galaxies reproduce the observed trends with stellar mass and total star formation at $z=5$.
    In contrast, the fixed-DTM model predicts systematically higher obscured fractions.
    This comparison shows that integrated dust attenuation depends not only on the total dust content but also on the star-to-dust geometry, and thus highlights the importance of modelling spatial dust distributions in high-redshift galaxies.

    \item Regarding the spatially resolved obscured fraction, we do not find a clear positive correlation between obscured fraction and stellar-mass surface density.
    A similar characteristic trend is observed in the ALMA-CRISTAL galaxies by \citet{Li24}.
    The relatively flat relation can be attributed to the ``DTM cavity'', where intense star formation in the central regions reduces the dust-to-stellar mass ratio.

    \item We use the well-sampled mock FIR SEDs to constrain the dust temperatures and dust-to-stellar mass ratios of our simulated galaxies and compare them with those of the ALPINE sample \citep{Sommovigo22}.
    The dust temperatures of the NCso galaxies, with a median of $47\,\rm K$, show reasonable agreement with those of the ALPINE sample, which has a median of $48\,\rm K$.
    The NCso galaxies have lower dust-to-stellar mass ratios than the ALPINE sample, with $\log_{10}(M_{\rm dust}/M_{\star})=-3.0$ compared to $-2.6$, where dust mass ($M_{\rm dust}$) is estimated from modified Blackbody fitting and stellar mass ($M_{\star}$) from SED fitting.
    This implies that our dust production prescription may require slightly more efficient dust production.

    \item Spatially resolved analysis of the dust temperature in the NCso galaxies reveals that the IR luminosities can be up to a factor of six higher than those predicted by assuming a fixed FIR SED shape \citep{Bethermin20}.
    The spatially resolved dust temperature increases with increasing specific star formation rate, as more intense radiation fields heat dust grains to higher equilibrium temperatures.
    The elevated dust temperatures, higher than one might expect from the scaling relation, further suggest that the central regions contain less dust at a given stellar mass.

\end{enumerate}

Using a rigorous comparison of cosmological simulations with the CRISTAL survey data, we find that live dust modelling reproduces dust properties, such as infrared surface density, effective radius of the dust continuum, and obscured fraction of star formation.
In the early Universe ($4<z<6$), galaxies are in the stage of ongoing build-up of their dust components, making a physically-motivated treatment of dust particularly important.
Meanwhile, the remaining differences found in spatially-resolved analysis with CRISTAL data imply that further improvement in dust modelling is required.
Adopting a different stoichiometry may be one possible way to improve dust modelling. 
In addition, coupling dust modelling with radiative transfer calculations may pave the way for understanding intensely star-forming galaxies at high redshift \citep{Curro26}.
Finally, extending this analysis to galaxy samples spanning a wider stellar mass range ($M_{\star} > 10^{10}M_{\odot}$) will enable a more statistically robust analysis.

%%%%%%%%%%%%%%%%%%%%%%%%%%%%%%%%%%%%%%%%%%%%%%%%
%%%%%%%%%%%%%%%%%%%%%%%%%%%%%%%%%%%%%%%%%%%%%%%%
%%%%%%%%%%%  [Acknowledgements]  %%%%%%%%%%%%%%%
%%%%%%%%%%%%%%%%%%%%%%%%%%%%%%%%%%%%%%%%%%%%%%%%
%%%%%%%%%%%%%%%%%%%%%%%%%%%%%%%%%%%%%%%%%%%%%%%%
\section*{Acknowledgements}
We thank Jinsu Rhee for constructive comments on the first draft. 
We also thank Juno Li for sharing the data points for the CRISTAL galaxies.
S.K.Y. acknowledges support from the Korean National Research Foundation (RS-2025-00514475; RS-2022-NR070872).
J.K.J acknowledges support from the Yonsei post-doctoral program (2026-12-0044).
This work was granted access to the HPC resources of KISTI under the allocation KSC-2024-CHA-0009.
The large data transfer was supported by KREONET, which is managed and operated by KISTI.

\section*{Data Availability}
The data underlying this article will be shared on reasonable request to the corresponding authors.

%%%%%%%%%%%%%%%%%%%% REFERENCES %%%%%%%%%%%%%%%%%%

\bibliographystyle{mnras}
\bibliography{ref}

\bsp
\label{lastpage}
\end{document}